\pdfoutput=1
\documentclass[11pt]{article}
\input{template_core/color_tokens}
\input{template_core/typography}
\input{template_core/layout}
\usepackage{microtype}
\usepackage{array}
\usepackage{authblk}

\newcommand{\PaperAuthorBlock}{}

\newcommand{\PaperCenteredAuthorNameFont}{\large\color{PaperInk}}
\newcommand{\PaperCenteredAuthorAffiliationFont}{\small\color{PaperMutedInk}}
\newcommand{\PaperCenteredAuthorEmailFont}{\small\color{PaperMutedInk}\ttfamily}
\newcommand{\PaperCenteredAuthorGap}{2.6em}
\newcommand{\PaperCenteredAuthorNameSep}{0.66em}
\newcommand{\PaperCenteredAuthorEmailSep}{0em}
\newcommand{\PaperCenteredAuthor}[3]{%
    \begin{tabular}[t]{@{}c@{}}
        {\PaperCenteredAuthorNameFont #1}\\[\PaperCenteredAuthorNameSep]
        {\PaperCenteredAuthorAffiliationFont #2}%
        \if\relax\detokenize{#3}\relax\else
            \\[\PaperCenteredAuthorEmailSep]{\PaperCenteredAuthorEmailFont #3}%
        \fi
    \end{tabular}}

\newcommand{\PaperNumberedAuthorFont}{\normalsize\color{PaperInk}}
\newcommand{\PaperNumberedAffiliationFont}{\scriptsize\color{PaperMutedInk}}
\newcommand{\PaperNumberedEmailFont}{\scriptsize\color{PaperMutedInk}\ttfamily}
\newcommand{\PaperNumberedColumnGap}{2.6em}
\newcommand{\PaperNumberedRowSep}{0.40em}
\newcommand{\PaperNumberedNameSep}{0.60em}
\newcommand{\PaperNumberedAffiliationSep}{0.15em}
\newcommand{\PaperNumberedInstituteEmailSep}{0.9em}
\newcommand{\PaperNumberedMark}[1]{\textsuperscript{#1}}
\makeatletter
\newcommand{\PaperNumberedIndexStyle}[1]{\def\PaperNumberedIndexStyle@name{#1}}
\def\PaperNumberedIndexStyle@name{number}
\def\PaperNumberedIndexStyle@number{number}
\def\PaperNumberedIndexStyle@symbol{symbol}
\expandafter\def\csname PaperNumberedAffSymbol@1\endcsname{\dag}
\expandafter\def\csname PaperNumberedAffSymbol@2\endcsname{\ddag}
\expandafter\def\csname PaperNumberedAffSymbol@3\endcsname{\S}
\expandafter\def\csname PaperNumberedAffSymbol@4\endcsname{\P}
\expandafter\def\csname PaperNumberedAffSymbol@5\endcsname{\textbardbl}
\expandafter\def\csname PaperNumberedAffSymbol@6\endcsname{\textbigcircle}
\expandafter\def\csname PaperNumberedAffSymbol@7\endcsname{\textopenbullet}
\newcommand{\PaperNumberedAffMark}[1]{%
    \edef\PaperNumberedAffMark@style{\PaperNumberedIndexStyle@name}%
    \ifx\PaperNumberedAffMark@style\PaperNumberedIndexStyle@number
        \PaperNumberedMark{#1}%
    \else
        \ifx\PaperNumberedAffMark@style\PaperNumberedIndexStyle@symbol
            \ifcsname PaperNumberedAffSymbol@#1\endcsname
                \PaperNumberedMark{\csname PaperNumberedAffSymbol@#1\endcsname}%
            \else
                \PackageError{template}{no symbol for affiliation index #1}{%
                    The table in template_core/author_layout.tex has marks for indices 1 to 7.
                    Add a line to it, or use \string\PaperNumberedIndexStyle{number}.}%
            \fi
        \else
            \PackageError{template}{Unknown affiliation index style `\PaperNumberedIndexStyle@name'}{%
                Use number or symbol for \string\PaperNumberedIndexStyle.}%
        \fi
    \fi}
\makeatother
\newcommand{\PaperNumberedAffiliation}[3]{%
    \PaperNumberedAffMark{#1}{\PaperNumberedAffiliationFont #2}%
    \hspace{\PaperNumberedInstituteEmailSep}%
    {\PaperNumberedEmailFont #3}}

\makeatletter
\def\PaperNumbered@tabular{\expandafter\tabular\expandafter{\PaperNumberedColumnSpec}}
\def\PaperNumbered@endtabular{\endtabular}
\def\PaperNumbered@columns#1{%
    \ifcase#1\relax
        \PackageError{template}{The numbered author layout takes two or three name columns}{}%
        \def\PaperNumberedColumnSpec{@{}l@{}}%
    \or
        \PackageError{template}{The numbered author layout takes two or three name columns}{}%
        \def\PaperNumberedColumnSpec{@{}l@{}}%
    \or
        \def\PaperNumberedColumnSpec{@{}l@{\hspace{\PaperNumberedColumnGap}}l@{}}%
    \or
        \def\PaperNumberedColumnSpec{@{}l@{\hspace{\PaperNumberedColumnGap}}l@{\hspace{\PaperNumberedColumnGap}}l@{}}%
    \else
        \PackageError{template}{The numbered author layout takes two or three name columns}{}%
        \def\PaperNumberedColumnSpec{@{}l@{}}%
    \fi}
\newcommand{\PaperUseCenteredAuthors}[3]{%
    \def\PaperAuthorBlock{%
        #1%
        \if\relax\detokenize{#2}\relax\else\hspace{\PaperCenteredAuthorGap}#2\fi
        \if\relax\detokenize{#3}\relax\else\hspace{\PaperCenteredAuthorGap}#3\fi}%
    \def\@author{\PaperAuthorBlock}}
\newcommand{\PaperUseNumberedAuthors}[3]{%
    \PaperNumbered@columns{#1}%
    \def\PaperAuthorBlock{%
        {\PaperNumberedAuthorFont
            \PaperNumbered@tabular
                #2
            \PaperNumbered@endtabular}\par
        \vspace{\PaperNumberedNameSep}%
        {\PaperNumberedAffiliationFont
            \begin{tabular}{@{}l@{}}
                #3
            \end{tabular}}}%
    \def\@author{\PaperAuthorBlock}}
\makeatother

\newcommand{\PaperIsoscelesAuthorFont}{\normalsize\color{PaperInk}}
\newcommand{\PaperIsoscelesAffiliationFont}{\small\color{PaperMutedInk}}
\newcommand{\PaperIsoscelesAuthorWidth}{0.22\linewidth}
\newcommand{\PaperIsoscelesAuthorGap}{0.06\linewidth}
\newcommand{\PaperIsoscelesRowSep}{0.20em}
\newcommand{\PaperIsoscelesAffiliationSep}{0.08em}
\makeatletter
\newcommand{\PaperUseThreeAuthorIsosceles}[4]{%
    \def\@author{%
        {\PaperIsoscelesAuthorFont\centering #1\par}%
        \vspace{\PaperIsoscelesRowSep}%
        {\PaperIsoscelesAuthorFont\centering
            \begin{minipage}[t]{\PaperIsoscelesAuthorWidth}
                \centering #2
            \end{minipage}%
            \hspace{\PaperIsoscelesAuthorGap}%
            \begin{minipage}[t]{\PaperIsoscelesAuthorWidth}
                \centering #3
            \end{minipage}\par}%
        \vspace{\PaperIsoscelesAffiliationSep}%
        {\PaperIsoscelesAffiliationFont\centering #4\par}%
    }%
}
\makeatother

\newcommand{\PaperTitleEqualMark}{\textsuperscript{\textasteriskcentered}}
\newcommand{\PaperTitleThanks}[1]{\PaperTitleEqualMark}
\newcommand{\PaperPrintTitleThanks}{%
    \begingroup
        \renewcommand{\thefootnote}{\textasteriskcentered}%
        \setcounter{footnote}{0}%
        \footnotetext{Equal contribution.}%
    \endgroup
}
\newcommand{\PaperTitleBlockSep}{0.65em}
\newcommand{\PaperTitleRuleSep}{0.40em}
\newcommand{\PaperTitleAbstractSep}{0.25em}
\newcommand{\PaperReferenceTitle}[2]{%
    \thispagestyle{plain}%
    \begin{center}
        {\LARGE\PaperHeadingFont\bfseries\color{PaperAccentDark}#1\par}
        \vspace{\PaperTitleBlockSep}
        #2\par
        \vspace{\PaperTitleRuleSep}
        {\color{PaperGold}\rule{\textwidth}{0.6pt}}
    \end{center}
    \vspace{\PaperTitleAbstractSep}
}
\newcommand{\PaperReferenceAbstract}[1]{%
    \begin{center}
        {\small\PaperHeadingFont\bfseries\color{PaperAccentDark} Abstract}
    \end{center}
    \vspace{-0.45em}
    \begin{quote}
        \small #1
    \end{quote}
    \vspace{0.15em}
}

\input{template_core/contents}
\usepackage{amsmath,amssymb,amsfonts,mathtools}
\allowdisplaybreaks
\usepackage{graphicx}
\graphicspath{{figures/}{./}}
\usepackage{booktabs}
\usepackage{algorithm}
\usepackage{algpseudocode}
\usepackage{enumitem}
\setlist[itemize]{leftmargin=2.2em,itemsep=2pt,topsep=2pt}
\setlist[enumerate]{leftmargin=2.2em,itemsep=2pt,topsep=2pt}
\usepackage{tikz}
\usetikzlibrary{positioning,calc,arrows.meta,shapes.geometric}
\usepackage[round,sort&compress]{natbib}
\usepackage{hyperref}
\hypersetup{colorlinks=true,linkcolor=PaperLink,citecolor=PaperCitation,urlcolor=PaperUrl,breaklinks=true,bookmarksnumbered=true}
\usepackage{bookmark}
\usepackage[capitalise,nameinlink,noabbrev,sort&compress]{cleveref}
\numberwithin{equation}{section}
\newif\ifdraft
\draftfalse
\providecommand{\PaperShortTitle}{Explicit PTF--NGCA Bounds}
\RequirePackage{titlesec}
\RequirePackage{fancyhdr}
\titleformat{\section}{\Large\PaperHeadingFont\bfseries\color{PaperAccentDark}}{\thesection}{0.7em}{}
\titleformat{\subsection}{\large\PaperHeadingFont\bfseries\color{PaperNavigation}}{\thesubsection}{0.7em}{}
\titleformat{\subsubsection}{\normalsize\PaperHeadingFont\bfseries\color{PaperNavigation}}{\thesubsubsection}{0.7em}{}
\titlespacing*{\section}{0pt}{3.0ex plus 0.5ex minus 0.2ex}{1.2ex}
\titlespacing*{\subsection}{0pt}{2.2ex plus 0.4ex minus 0.2ex}{0.8ex}
\titlespacing*{\subsubsection}{0pt}{1.6ex plus 0.3ex minus 0.2ex}{0.6ex}
\titleformat{\paragraph}[runin]{\normalsize\PaperBodyFont\bfseries\color{PaperInk}}{}{0pt}{}
\titlespacing*{\paragraph}{0pt}{1.4ex plus 0.4ex minus 0.2ex}{0.9em}
\RequirePackage[font=small,labelfont={bf,sf,color=PaperAccent},labelsep=colon]{caption}

\newcommand{\PaperHeaderSection}[1]{\markboth{}{#1}}
\newcommand{\PaperHeaderBaselineShift}{0pt}
\renewcommand{\headrulewidth}{0.45pt}
\renewcommand{\headrule}{\hbox to\headwidth{\color{PaperGold}\leaders\hrule height \headrulewidth\hfill}}
\fancypagestyle{plain}{\fancyhf{}\fancyfoot[C]{\small\PaperHeadingFont\color{PaperNavigation}\thepage}\renewcommand{\headrulewidth}{0pt}}

\usepackage{amsthm}
\usepackage{thm-restate}
\usepackage{tcolorbox}
\usepackage{needspace}

\newcommand{\PaperTheoremHeadFont}{\PaperHeadingFont\bfseries}
\newcommand{\PaperTheoremBodyFont}{\itshape}
\newcommand{\PaperDefinitionHeadFont}{\PaperHeadingFont\bfseries}
\newcommand{\PaperDefinitionBodyFont}{\normalfont}
\newcommand{\PaperRemarkHeadFont}{\PaperHeadingFont\itshape}
\newcommand{\PaperRemarkBodyFont}{\normalfont}
\newtheoremstyle{paperplain}
  {0pt}{0pt}{\PaperTheoremBodyFont}{0pt}{\PaperTheoremHeadFont}{.}{0.5em}{}
\newtheoremstyle{paperdefinition}
  {0pt}{0pt}{\PaperDefinitionBodyFont}{0pt}{\PaperDefinitionHeadFont}{.}{0.5em}{}
\newtheoremstyle{paperremark}
  {0pt}{0pt}{\PaperRemarkBodyFont}{0pt}{\PaperRemarkHeadFont}{.}{0.5em}{}

\theoremstyle{paperplain}
\newtheorem{theorem}{Theorem}[section]
\newtheorem{lemma}[theorem]{Lemma}
\newtheorem{proposition}[theorem]{Proposition}
\newtheorem{corollary}[theorem]{Corollary}
\newtheorem{conjecture}[theorem]{Conjecture}
\newtheorem{fact}[theorem]{Fact}

\theoremstyle{paperdefinition}
\newtheorem{definition}[theorem]{Definition}

\theoremstyle{paperremark}
\newtheorem{remark}[theorem]{Remark}

\newcommand{\PaperDefinitionBlockStyle}[1]{%
  \tcolorboxenvironment{#1}{
    boxrule=0pt,
    colback=PaperDefinitionLight,
    arc=1.2mm,
    left=7pt,
    right=7pt,
    top=4pt,
    bottom=4pt,
    before=\Needspace{12\baselineskip},
    before skip=8pt,
    after skip=8pt
  }%
}
\newcommand{\PaperRemarkBlockStyle}[1]{%
  \tcolorboxenvironment{#1}{
    boxrule=0pt,
    colback=white,
    arc=1.2mm,
    frame empty,
    left=7pt,
    right=7pt,
    top=4pt,
    bottom=4pt,
    before=\Needspace{10\baselineskip},
    before skip=7pt,
    after skip=7pt
  }%
}

\floatstyle{ruled}
\restylefloat{algorithm}
\newcommand{\PaperAlgorithmLabelFont}{\bfseries}
\newcommand{\PaperAlgorithmCaptionFont}{\small\PaperBodyFont\color{PaperInk}}
\newcommand{\PaperAlgorithmBodyFont}{\small\PaperBodyFont\color{PaperInk}}
\newcommand{\PaperAlgorithmLineNumberFont}{\footnotesize\PaperBodyFont\color{PaperMutedInk}}
\newcommand{\PaperAlgorithmCommentFont}{\footnotesize\PaperBodyFont\itshape\color{PaperMutedInk}}
\newcommand{\PaperAlgorithmInputFont}{\PaperBodyFont\bfseries\color{PaperNavigation}}
\newcommand{\PaperAlgorithmOutputFont}{\PaperBodyFont\bfseries\color{PaperNavigation}}
\newcommand{\PaperAlgorithmKeywordFont}{\PaperBodyFont\bfseries\color{PaperInk}}
\newcommand{\PaperAlgorithmProcedureFont}{\PaperBodyFont\mdseries\color{PaperInk}}
\newcommand{\PaperAlgorithmInputText}{Input:}
\newcommand{\PaperAlgorithmOutputText}{Output:}
\DeclareCaptionFont{paperalgorithmlabel}{\PaperAlgorithmLabelFont}
\DeclareCaptionFont{paperalgorithmcaption}{\PaperAlgorithmCaptionFont}
\algrenewcommand{\algorithmicrequire}{\PaperAlgorithmInputFont\PaperAlgorithmInputText}
\algrenewcommand{\algorithmicensure}{\PaperAlgorithmOutputFont\PaperAlgorithmOutputText}
\algrenewcommand{\algorithmiccomment}[1]{\hfill{\PaperAlgorithmCommentFont\(\triangleright\)~#1}}
\algrenewcommand{\alglinenumber}[1]{{\PaperAlgorithmLineNumberFont #1}}
\algrenewcommand{\algorithmicif}{\PaperAlgorithmKeywordFont if}
\algrenewcommand{\algorithmicthen}{\PaperAlgorithmKeywordFont then}
\algrenewcommand{\algorithmicelse}{\PaperAlgorithmKeywordFont else}
\algrenewcommand{\algorithmicfor}{\PaperAlgorithmKeywordFont for}
\algrenewcommand{\algorithmicwhile}{\PaperAlgorithmKeywordFont while}
\algrenewcommand{\algorithmicdo}{\PaperAlgorithmKeywordFont do}
\algrenewcommand{\algorithmicend}{\PaperAlgorithmKeywordFont end}
\algrenewcommand{\algorithmicprocedure}{\PaperAlgorithmKeywordFont procedure}
\algrenewcommand{\textproc}[1]{{\PaperAlgorithmProcedureFont #1}}
\algrenewcommand{\algorithmicreturn}{\PaperAlgorithmKeywordFont return}
\AtBeginEnvironment{algorithmic}{\PaperAlgorithmBodyFont}
\newcommand{\PaperPlainBlockStart}{%
  \begin{tcolorbox}[
    boxrule=0pt,
    colback=PaperAccentPale, arc=1.2mm,
    left=7pt, right=7pt, top=4pt, bottom=4pt,
    before=\Needspace{12\baselineskip}, before skip=8pt, after skip=8pt]
}
\newcommand{\PaperPlainBlockEnd}{\end{tcolorbox}}

\AtBeginDocument{%
  \pretocmd{\theorem}{\PaperPlainBlockStart}{}{}
  \apptocmd{\endtheorem}{\PaperPlainBlockEnd}{}{}
  \pretocmd{\lemma}{\PaperPlainBlockStart}{}{}
  \apptocmd{\endlemma}{\PaperPlainBlockEnd}{}{}
  \pretocmd{\proposition}{\PaperPlainBlockStart}{}{}
  \apptocmd{\endproposition}{\PaperPlainBlockEnd}{}{}
  \pretocmd{\corollary}{\PaperPlainBlockStart}{}{}
  \apptocmd{\endcorollary}{\PaperPlainBlockEnd}{}{}
  \pretocmd{\conjecture}{\PaperPlainBlockStart}{}{}
  \apptocmd{\endconjecture}{\PaperPlainBlockEnd}{}{}
  \pretocmd{\fact}{\PaperPlainBlockStart}{}{}
  \apptocmd{\endfact}{\PaperPlainBlockEnd}{}{}
  \PaperDefinitionBlockStyle{definition}%
  \PaperDefinitionBlockStyle{assumption}%
  \PaperDefinitionBlockStyle{example}%
  \PaperDefinitionBlockStyle{problem}%
  \PaperDefinitionBlockStyle{openproblem}%
  \PaperRemarkBlockStyle{remark}%
  \PaperRemarkBlockStyle{claim}%
}

\crefname{theorem}{Theorem}{Theorems}\Crefname{theorem}{Theorem}{Theorems}
\crefname{lemma}{Lemma}{Lemmas}\Crefname{lemma}{Lemma}{Lemmas}
\crefname{proposition}{Proposition}{Propositions}\Crefname{proposition}{Proposition}{Propositions}
\crefname{corollary}{Corollary}{Corollaries}\Crefname{corollary}{Corollary}{Corollaries}
\crefname{conjecture}{Conjecture}{Conjectures}\Crefname{conjecture}{Conjecture}{Conjectures}
\crefname{fact}{Fact}{Facts}\Crefname{fact}{Fact}{Facts}
\crefname{definition}{Definition}{Definitions}\Crefname{definition}{Definition}{Definitions}
\crefname{assumption}{Assumption}{Assumptions}\Crefname{assumption}{Assumption}{Assumptions}
\crefname{example}{Example}{Examples}\Crefname{example}{Example}{Examples}
\crefname{problem}{Problem}{Problems}\Crefname{problem}{Problem}{Problems}
\crefname{openproblem}{Open Problem}{Open Problems}\Crefname{openproblem}{Open Problem}{Open Problems}
\crefname{remark}{Remark}{Remarks}\Crefname{remark}{Remark}{Remarks}
\crefname{claim}{Claim}{Claims}\Crefname{claim}{Claim}{Claims}
\crefname{algorithm}{Algorithm}{Algorithms}\Crefname{algorithm}{Algorithm}{Algorithms}

\makeatletter

\@ifundefined{theHassumption}{}{}
\@ifundefined{theHdefinition}{}{}
\@ifundefined{theHremark}{}{}
\@ifundefined{theHfact}{}{}
\makeatother

\DeclarePairedDelimiter{\abs}{\lvert}{\rvert}
\DeclarePairedDelimiter{\norm}{\lVert}{\rVert}

\DeclarePairedDelimiterX{\inner}[2]{\langle}{\rangle}{#1,#2}
\newcommand{\R}{\mathbb{R}}
\newcommand{\E}{\mathbb{E}}
\newcommand{\Prob}{\mathbb{P}}

\newcommand{\G}{\mathcal{N}(0,1)}
\newcommand{\Gd}{\mathcal{N}(0,I_d)}
\newcommand{\Acomp}{\mathsf{A}}
\newcommand{\chisq}{\chi^2}
\newcommand{\Adv}{\operatorname{Adv}}
\newcommand{\hidden}{M_{\Acomp,v}}
\newcommand{\dd}{\mathrm{d}}
\newcommand{\sphere}{\mathbb{S}}
\newcommand{\TV}{\operatorname{TV}}
\newcommand{\1}{\mathbf{1}}
\newcommand{\cdir}{C_{\mathrm{dir}}}
\newcommand{\ksrc}{K_{\mathrm{src}}}
\newcommand{\etr}{c_{\mathrm{trunc}}}
\newcommand{\sgn}{\operatorname{sign}}
\newcommand{\Sign}{\operatorname{sgn}}
\newcommand{\fnorm}[1]{\left\|#1\right\|_{F}}
\newcommand{\opnorm}[1]{\left\|#1\right\|_{\mathrm{op}}}
\newcommand{\cutoff}{\varphi_{\mathrm{cut}}}
\newcommand{\etadir}{\eta_{\mathrm{dir}}}
\newcommand{\Cder}{C_{\mathrm{der}}}

\renewcommand{\subsectionmark}[1]{}
\renewcommand{\PaperShortTitle}{Explicit PTF--NGCA Bounds}
\title{Untruncated Mollification and Explicit PTF Lower Bounds for Non-Gaussian Component Analysis}
\author{Mingda Wan, Deyuan Liu, Yihao Hu, Yuxiang Huang, Liuming Xu, Jiacai Cai, Xinyuan Huang, Yufeng Li, Jingpeng Han, and Xiuyang Wu}
\affil{}
\date{}
\hypersetup{pdftitle={Untruncated Mollification and Explicit PTF Lower Bounds for Non-Gaussian Component Analysis},pdfauthor={Mingda Wan, Deyuan Liu, Yihao Hu, Yuxiang Huang, Liuming Xu, Jiacai Cai, Xinyuan Huang, Yufeng Li, Jingpeng Han, Xiuyang Wu}}
\PaperNumberedIndexStyle{symbol}
\renewcommand{\thanks}[1]{\PaperTitleEqualMark\,}
\PaperUseNumberedAuthors{3}{%
Mingda Wan\thanks{Equal contribution.}\PaperNumberedAffMark{1} & Deyuan Liu\thanks{Equal contribution.}\PaperNumberedAffMark{1} & Yihao Hu\thanks{Equal contribution.}\PaperNumberedAffMark{1}\\[\PaperNumberedRowSep]
Yuxiang Huang\PaperNumberedAffMark{2} & Liuming Xu\PaperNumberedAffMark{2} & Jiacai Cai\PaperNumberedAffMark{3}\\[\PaperNumberedRowSep]
Xinyuan Huang\PaperNumberedAffMark{4} & Yufeng Li\PaperNumberedAffMark{4} & Jingpeng Han\PaperNumberedAffMark{3}\\[\PaperNumberedRowSep]
Xiuyang Wu\PaperNumberedAffMark{5}\\
}{%
\PaperNumberedAffiliation{1}{Westlake University}{\{wanmingda,\,liudeyuan,\,huyihao64\}@westlake.edu.cn}\\[\PaperNumberedAffiliationSep]
\PaperNumberedAffiliation{2}{Independent Researcher}{amokay669@foxmail.com,\,no.2.cottonmill@gmail.com}\\[\PaperNumberedAffiliationSep]
\PaperNumberedAffiliation{3}{Shenzhen University}{\{2510267022,\,2510263002\}@mails.szu.edu.cn}\\[\PaperNumberedAffiliationSep]
\PaperNumberedAffiliation{4}{The Hong Kong Polytechnic University}{\{25027826g,\,25124975g\}@connect.polyu.hk}\\[\PaperNumberedAffiliationSep]
\PaperNumberedAffiliation{5}{Tsinghua University}{wuxiuyan25@mails.tsinghua.edu.cn}\\
}
\begin{document}
\PaperReferenceTitle
    {Untruncated Mollification and Explicit PTF Lower Bounds:\\ Non-Gaussian Component Analysis}
    {\PaperAuthorBlock}
\PaperReferenceAbstract{We study the sample complexity of non-Gaussian component analysis (NGCA) against polynomial threshold function (PTF) tests. Diakonikolas et al. (FOCS 2025) proved, by directional mollification, that degree-$k$ PTFs need $d^{(1/4-c)m}$ samples for components matching $m$ Gaussian moments. That lower bound is restricted to even orders and leaves the constant in its degree budget unspecified; two questions remained open: whether a chi-square promise on the component, which raises the low-degree and statistical-query exponent to $1/2$, also helps against PTFs, and whether odd moment-matching orders are covered. The scalar replacement needs no truncation: the degree-$(m-1)$ Taylor polynomial can be canceled under the untruncated law, whereas the earlier proof works on a truncated law and returns to the original one. An explicit Gevrey-$4/3$ cutoff bounds every directional derivative of the mollified test by an explicit prefactor times a power $7/3$ of the degree, giving a fully explicit bound: for every $c\in(0,1/4)$ and every even moment-matching order $m\ge2$, with no absolute-continuity or chi-square assumption on the component, no degree-$k$ PTF test has advantage more than $0.11$ with at most $d^{(1/4-c)m}$ samples, once the degree and $m$ are at most $d^{c/8}$ and the dimension exceeds an explicit threshold that depends on $c$. A chi-square promise buys odd orders and removes a Markov penalty, but not the leading exponent: if the component is absolutely continuous with Pearson divergence at most $B<\infty$ and $\log(1+B)$ at most a fixed power of $d$, the coefficient of the degree budget in the sample exponent improves from $7/3+1/2$ to $7/3$, and odd orders $m\ge3$ are covered when $\log(1+B)\le\beta m\log d$ with $\beta>0$ small enough that the sample exponent stays positive, at a further cost $\beta/2$ in the exponent, and it exceeds the even-order bound at order $m-1$ only if $1+B<\sqrt d$. The leading exponent is forced by the order-two projection loss of this mollifier, so a larger exponent requires a different mollifier or projection analysis. Two explicit families satisfy the chi-square bounds at a fixed total-variation distance from the Gaussian: a Gauss--Hermite family for every even order from 30 on, once the dimension exceeds a threshold that depends on the parameters, and an explicit Chebyshev-sign family for every order, even or odd, whose Pearson divergence is below $0.22$; with the odd-order bound, the exponent $1/4-c$ holds at both parities.
}
\PaperPrintTitleThanks
\PaperPrintContents
\section{Introduction}
\label{sec:introduction}

Non-Gaussian component analysis tests whether $n$ samples in $\R^d$ are standard normal or deviate from Gaussianity along one unknown direction $v\in\sphere^{d-1}$, shared by all samples. A degree-at-most-$k$ polynomial-threshold function (PTF) applies a discontinuous sign to a joint polynomial of the samples. Consequently, the usual expansion of a low-degree expectation is unavailable at the threshold. \citet{diakonikolas2025ptfngca} address this obstacle with a directional mollifier and prove a lower bound of order $d^{(1/4-c)m}$ for arbitrary even-order $m$-moment-matching components.

The mollifier replaces the threshold by a smooth test on a line, but the scalar replacement still requires an exact cancellation. The proof of \citet{diakonikolas2025ptfngca} obtains it for a truncated scalar law and then returns to the original one (their Lemma~3.6). We cancel the degree-$(m-1)$ Taylor polynomial at the origin under the untruncated law and estimate the exterior using either a matched moment or a chi-square tail, so no truncation step is needed. The other quantitative ingredient is the mollifier itself: absorbing numerical constants into a high power of $k+q$ would inflate the admissible degree exponent. We prove that the $q$-th directional derivative of the mollified test along one sample is at most $\Cder^q(k+q)^{\ksrc q}d^{-c_gq/2}$, with $\Cder=1072$ and $\ksrc=7/3$. Here $c_g\in(0,1/2)$ is the decay rate in the dimension and $q$ the derivative order (\Cref{prop:source-pointwise-contract}). The exponent has two sources: one power of $k+q$ comes from differentiating the $k$ cutoff factors and the ratio factors, and the further $4/3$ from a Gevrey cutoff of order $4/3$. The prefactor $\Cder^m$ is absorbed by an arbitrary margin, while the power $(k+m)^{\ksrc m}$ determines the coefficient of the degree budget in the sample exponent.

\paragraph{Results.}
\Cref{thm:main} gives an explicit, non-asymptotic lower bound for every even-order moment-matching law, with no absolute continuity or finite chi-square requirement. \Cref{cor:conservative} writes it in the form of Theorem~1.6 of \citet{diakonikolas2025ptfngca}: for every $c\in(0,1/4)$, no PTF of degree $k\le d^{c/8}$ has advantage more than $0.11$ on $n\le d^{(1/4-c)m}$ samples, once $d$ exceeds an explicit threshold. The form and the range of $c$ are theirs; the budget constant $8$ is explicit here and, by \Cref{rem:cstar-eight}, cannot be lowered within \Cref{thm:main}, while the constant implicit in their proof is not determined.

\Cref{prop:chisq-route} adds the hypothesis that the component is absolutely continuous with Pearson divergence at most $B<\infty$, and that $\log(1+B)$ is small. For even $m$, $\log(1+B)$ must lie below a fixed power of $d$ that does not depend on $m$, $n$ or $k$ (\Cref{prop:chisq-route}). The exterior Markov bound then becomes a Gaussian tail, and the coefficient of the degree budget in the sample exponent drops from $\ksrc+1/2$ to $\ksrc$. That is a smaller gain than in low-degree and statistical-query models, where \citet{diakonikolas2025ptfngca} reach $(m+1)(1/2-c')$ at either parity (\Cref{rem:ldlr-comparison}); in the mollifier the loss occurs at the order-two projection, before the tail estimate. For odd $m\ge3$ the budget is $\log(1+B)\le\beta m\log d$, the exponent loses a further $\beta/2$, and the interior acquires only $\sqrt{B+1}$, not $(2m)^{m/2}$, because Taylor's denominator $m!$ remains. The odd-order bound is not an unconditional gain: its hypotheses imply the even-order budget, so the fair comparison is with the even-order bound at order $m-1$, and the odd-order bound is the larger of the two only if $1+B<\sqrt d$; \Cref{rem:no-gain} states the condition exactly.

\paragraph{Contributions and organization.}
The paper makes three contributions. First, it removes the truncated-distribution step from the scalar replacement: the degree-$(m-1)$ Taylor polynomial is cancelled directly under the untruncated law, with the exterior controlled by a matched moment or a chi-square tail. Second, it makes the mollifier derivative bound explicit: an explicit Gevrey-$4/3$ cutoff, an arithmetic--geometric-mean bound on the branching product, and a tighter regular-event estimate give $\Cder=1072$ and $\ksrc=7/3$, with the prefactor separated from the degree-growth exponent (\Cref{prop:source-pointwise-contract}, proved in \Cref{app:source-contract-package}). Third, it quantifies the effect of a bounded Pearson divergence: the even-order coefficient drops from $\ksrc+1/2$ to $\ksrc$ and the odd-order case is covered under a budget on $\log(1+B)$ (\Cref{prop:chisq-route}), and the order-two projection loss is identified as the source of the leading $1/4$ (\Cref{prop:radial-quadratic-sharpness}). Two component families show that these bounds apply to components a fixed total-variation distance from the Gaussian: a Gauss--Hermite family for even orders (\Cref{prop:constant-tv-component}, \Cref{rem:constant-tv-budget}) and an explicit Chebyshev-sign family for every order, even or odd, with Pearson divergence below $0.22$ (\Cref{prop:chebyshev-sign-component}); with the odd-order bound, the exponent $1/4-c$ holds at every parity (\Cref{cor:every-parity}).

\Cref{sec:problem} introduces the model and mollifier, \Cref{sec:results} states the lower bounds, and \Cref{sec:proof-idea} proves both through the untruncated scalar replacement, with the remaining non-asymptotic calculation in \Cref{app:replacement-proof}. \Cref{app:source-contract-package} proves the regular-direction and mollifier derivative bounds, \Cref{sub:witness-families} states and \Cref{app:component-family} proves the moment-matching component families, and \Cref{app:notation-ledger} summarizes the notation.

\section{Model and directional mollifier}
\label{sec:problem}

Write $\G$ for the standard Gaussian law on $\R$ with density $\varphi$, and $\Gd$ for the standard Gaussian law on $\R^d$. If $\Acomp\ll\G$ has Radon--Nikodym derivative $r=\dd\Acomp/\dd\G$, its Pearson divergence is
\begin{equation}
\label{eq:chisq-def}
\chisq(\Acomp\|\G)
\coloneqq
\int_\R (r-1)^2\,\dd\G
=\norm{r}_{L^2(\G)}^2-1.
\end{equation}
Absolute continuity is required only in the chi-square route.

For $v\in\sphere^{d-1}$, let $\Pi_v\coloneqq I_d-vv^\top$, and let $\hidden$ be the law of $X=\xi v+Z$, where $\xi\sim\Acomp$ and $Z\sim\mathcal{N}(0,\Pi_v)$ are independent. The shared-direction alternative and the PTF advantage are
\[
M_{\Acomp}^{(n)}
\coloneqq\E_{v\sim\mathrm{Unif}(\sphere^{d-1})}\bigl[\hidden^{\otimes n}\bigr],
\qquad
\Adv_{\Acomp,n}(p)
\coloneqq\abs[\big]{\E_{M_{\Acomp}^{(n)}}[\sgn(p)]-\E_{\Gd^{\otimes n}}[\sgn(p)]},
\]
where $\sgn(u)\coloneqq\1_{\{u\ge0\}}$ is the zero/one-valued threshold indicator, not the $\{-1,0,1\}$ sign function. The zero polynomial has advantage zero. Throughout, $d,n,k\ge1$ are integers and $p:(\R^d)^n\to\R$ has total degree at most $k$. When a law $\Acomp$ is said to match the first $m$ moments of $\G$, we require $\E_{\Acomp}|\xi|^m<\infty$ and $\E_{\Acomp}[\xi^t]=\E_{\G}[\xi^t]$ for every integer $0\le t\le m$; this includes the absolute integrability needed by the Taylor and Markov estimates.

\begin{definition}[Directional derivative tensor]
\label{def:directional-tensor}
For integers $t\ge1$, $X=(x^{(1)},\ldots,x^{(n)})\in(\R^d)^n$, and $v\in\sphere^{d-1}$, define $p^{[t],v}(X)\in\R^{[n]^t}$ by
\[
\bigl(p^{[t],v}(X)\bigr)_{i_1,\ldots,i_t}
\coloneqq D_{i_1,v}\cdots D_{i_t,v}p(X)
=\inner[\big]{v^{\otimes t}}{M^{(i_1,\ldots,i_t)}(X)},
\]
where $D_{i,v}$ differentiates the $i$-th sample along $v$ and $M^{(i_1,\ldots,i_t)}(X)$ is the corresponding block of $\nabla^tp(X)$. These blocks partition $\nabla^tp(X)$, so their squared Frobenius norms sum to $\fnorm{\nabla^tp(X)}^2$. Set $p^{[0],v}(X)\coloneqq p(X)$.
\end{definition}

The degree budget controls when the cutoff remains inactive on a typical Gaussian input.

\subsection{The mollifier and its standing bounds}
\label{sub:source-contracts}

The tolerance $\etadir\coloneqq0.05$ controls the Gaussian measure of the irregular inputs along a regular direction and is reused by the sandwich (at least $0.99$ of the directions are regular); $\varepsilon$ is reserved for the sample-exponent margin. We use the non-strict degree bound because the cutoff equals one on the closed interval $[-1,1]$.

\begin{proposition}[Degree regime]
\label{prop:degree-regime}
Fix $\rho\in(0,1/4)$ and $\alpha\in(0,\rho/8)$, and set $\cdir=32$. For every integer $k\ge1$ with $k\le d^\alpha$ and every $d\ge640^{8/(\rho-8\alpha)}$, the degree condition is $\cdir k/\etadir\le d^{\rho/8}$.
\end{proposition}

\begin{proof}
Since $\cdir/\etadir=640$ and $k\le d^\alpha$, we have $(\cdir k/\etadir)d^{-\rho/8}\le640d^{-(\rho-8\alpha)/8}\le1$ by the assumed lower bound on $d$.
\end{proof}

The next proposition makes the derivative tensors small relative to $|p(X)|$ for almost every direction.

\begin{proposition}[Regular direction]
\label{prop:regular-direction}
Let $d,n,k\ge1$ be integers, and let $p:(\R^d)^n\to\R$ be a nonzero polynomial of degree at most $k$. Set $\cdir=32$. With probability at least $0.99$ over $v\sim\mathrm{Unif}(\sphere^{d-1})$,
\begin{equation}
\label{eq:source-direction-contract-display}
\Prob_{X\sim\Gd^{\otimes n}}\!\left[
\forall t\in[k],\quad
\fnorm{p^{[t],v}(X)}
\le\Bigl(\frac{\cdir k}{\etadir}\Bigr)^{4t}d^{-t/4}\abs{p(X)}
\right]\ge1-\etadir.
\end{equation}
The complete proof is in \Cref{sub:mollifier-regular-direction}.
\end{proposition}

The mollifier smooths the sign test without changing it on the regular event, by suppressing exactly the points where a directional derivative is too large relative to $|p(x)|$.

\begin{definition}[Directional mollifier]
\label{def:directional-source-mollifier}
Fix $v\in\sphere^{d-1}$, $\rho\in(0,1/4)$, and $c_g\coloneqq1/2-\rho$. Let $\cutoff:\R\to[0,1]$ be the cutoff from \Cref{lem:explicit-smooth-cutoff}, equal to $1$ on $[-1,1]$ and $0$ outside $[-3,3]$. For $p(x)\neq0$, define
\[
g_{p,v}(x)
\coloneqq\prod_{t=1}^{k}\cutoff\!\left(
\frac{d^{c_gt}\fnorm{p^{[t],v}(x)}^2}{p(x)^2}
\right),
\qquad
h_{p,v}(x)\coloneqq\sgn(p(x))\,g_{p,v}(x).
\]
Set $g_{p,v}(x)=h_{p,v}(x)=0$ on $\{p=0\}$. Then $g_{-p,v}=g_{p,v}$.
\end{definition}

On the regular event each cutoff argument is at most one, so smoothing does not alter the sign test there (\Cref{prop:mollifier-branch-renormalization}, proved in \Cref{sub:mollifier-regular-direction}).

On a replacement line, either a reference point with small derivative ratios propagates smoothness across the whole interval, or the mollified test vanishes there.

\begin{proposition}[Pointwise derivative bound on a replacement line]
\label{prop:source-pointwise-contract}
Suppose $d,n,k\ge1$ are integers, $p:(\R^d)^n\to\R$ has degree at most $k$, $i\in[n]$, $v\in\sphere^{d-1}$, and all coordinates other than the scalar projection $\xi$ of the $i$-th sample along $v$ are fixed. Let $c_g\in(0,1/2)$ and $c_t>0$ satisfy $\Delta\coloneqq c_g/2-c_t>0$, and set $I=[-d^{c_t},d^{c_t}]$ and $d_{\mathrm{loc}}(\Delta)=(60(e^4-1))^{1/\Delta}$. If $d\ge d_{\mathrm{loc}}(\Delta)$, exactly one of the following holds.
\begin{enumerate}[label=\textup{(\roman*)}]
  \item \textbf{Well-behaved branch.} There is $\xi^*\in I$ with $\fnorm{p^{[r],v}(\xi^*)}^2\le3d^{-c_gr}p(\xi^*)^2$ for every $r\in[k]$ (the case $p(\xi^*)=0$ forces the line polynomial to vanish identically and $h_{\pm p,v}\equiv0$ on $I$). In both cases $h_{\pm p,v}$ are $C^\infty$ on $I$ and, for every integer $q\ge0$ and every $\xi\in I$,
  \begin{equation}
  \label{eq:source-all-order-contract}
  \abs[\big]{D_{i,v}^q h_{\pm p,v}(\xi)}
  \le\Cder^q(k+q)^{\ksrc q}d^{-c_gq/2},
  \qquad \Cder=1072,\quad\ksrc=7/3.
  \end{equation}
  \item \textbf{Vanishing branch.} No such reference point exists, and $h_{\pm p,v}=0$ throughout $I$.
\end{enumerate}
The complete proof is in \Cref{sub:mollifier-all-order}.
\end{proposition}

\subsection{Proof overview of the standing bounds}
\label{sub:mollifier-roadmap}

The proof of \Cref{prop:regular-direction,prop:source-pointwise-contract} has four distinct steps. First, \Cref{lem:scalar-relative-anticoncentration} gives scalar relative anti-concentration $\Prob(|r(X)|\le\eta|D_Yr(X)|)\le4q^2\eta$. Random output projections and Paley--Zygmund lift it to the vector bound $\Prob(\norm{f(X)}_2\le\eta\fnorm{M_X})\le4096(q+1)^2\eta$. Iterating over derivative orders yields, with probability at least $1-\delta$,
\[
\fnorm{\nabla^t p(X)}
\le\Bigl(4096\frac{(k+1)^3}{\delta}\Bigr)^t|p(X)|
\qquad(0\le t\le k).
\]
Second, \Cref{lem:spherical-projection-interface} writes $W_t=\E_v[v^{\otimes t}(v^{\otimes t})^\top]$ and uses Wick's formula to obtain $\opnorm{W_t}\le\fnorm{W_t}\le(2t)^td^{-t/2}$, hence
\[
\E_v\!\left[\frac{\fnorm{p^{[t],v}(X)}}{\fnorm{\nabla^tp(X)}}\right]
\le(2t)^{t/2}d^{-t/4}.
\]
Markov aggregation with weights $w_t=6/(\pi^2t^2)$ gives $99\%$ of directions with expected aggregate at most $100$, and a second Markov step at level $2500$ intersects with slow growth at $\delta=0.01$. The numerical estimate $4113\cdot6553600<640^4$ proves \Cref{prop:regular-direction} with $\cdir=32$. On the resulting event, the degree condition of \Cref{prop:degree-regime} makes each cutoff argument at most one, proving \Cref{prop:mollifier-branch-renormalization}.

Third, the Gevrey cutoff of \Cref{lem:explicit-smooth-cutoff} satisfies $\norm{\cutoff^{(a)}}_\infty\le26^a a^{4a/3}$. If a reference point $\xi^*$ exists on a replacement line, exact polynomial Taylor expansion propagates the ratio bound $\fnorm{p^{[r],v}(\xi)}^2\le\tfrac{61}{19}d^{-c_gr}p(\xi)^2$ to every $\xi\in I$.
\Cref{lem:good-branch-smoothness} then shows that either the line polynomial vanishes identically, or it is zero-free on $I$ and the mollified tests are $C^\infty$ there.

Finally, differentiating $g_{p,v}$ $q$ times produces cutoff factors of total order at most $q$ and a multiset $\mathcal B$ of ratio factors with $|\mathcal B|\le2q$, each ratio being a contraction of two directional derivative tensors, of orders $b$ and $c$, divided by the squared value of the polynomial on the line. A cutoff differentiation adds at most two ratio factors, while a ratio differentiation adds at most one. The $\ell_1$ coefficient weight is at most $[4(k+q)]^q$ by AM--GM, each ratio contributes at most $\tfrac{61}{19}d^{-c_g(b+c)/2}$, and the cutoff product is at most $(26q^{4/3})^q$. Combining these bounds gives
\[
[4(k+q)]^q(26q^{4/3})^q(61/19)^{2q}d^{-c_gq/2}
\le1072^q(k+q)^{(7/3)q}d^{-c_gq/2},
\]
which is \eqref{eq:source-all-order-contract}.

A sandwich converts the mollified bounds back to the threshold test, using a failure probability only under the Gaussian null.

\begin{lemma}[One-sided Gaussian sandwich]
\label{lem:renormalized-sandwich}
Let $p:(\R^d)^n\to\R$ be a nonzero polynomial of degree at most $k$, fix $\rho\in(0,1/4)$ and $c_g=1/2-\rho$, and assume the degree condition of \Cref{prop:degree-regime}. Fix any $v$ satisfying the inner event of \eqref{eq:source-direction-contract-display}, and let $\Acomp$ be any probability law on $\R$. If both mollified gaps satisfy $\abs{\E_{\hidden^{\otimes n}}[h_{\pm p,v}]-\E_{\Gd^{\otimes n}}[h_{\pm p,v}]}\le\delta$, then the sign-test gap for that same $v$ is at most $\delta+\etadir$.
\end{lemma}

\begin{proof}
Pointwise, $h_{p,v}\le\sgn(p)\le1-h_{-p,v}$ because $0\le g_{p,v}=g_{-p,v}\le1$ and $\sgn(0)=1$. Let $E_v$ be the inner event of \eqref{eq:source-direction-contract-display} intersected with $\{p\neq0\}$, and write $\mu=\hidden^{\otimes n}$ and $\gamma=\Gd^{\otimes n}$. Since a nonzero polynomial has a Gaussian-null zero set, $\gamma(E_v)\ge1-\etadir$. On $E_v$, \Cref{prop:mollifier-branch-renormalization} gives $g_{p,v}=1$, hence $h_{p,v}=\sgn(p)=1-h_{-p,v}$. Therefore
\begin{align*}
\E_\mu[\sgn(p)]
&\le\E_\mu[1-h_{-p,v}]
\le\E_\gamma[1-h_{-p,v}]+\delta
\le\E_\gamma[\sgn(p)]+\gamma(E_v^c)+\delta,\\
\E_\mu[\sgn(p)]
&\ge\E_\mu[h_{p,v}]
\ge\E_\gamma[h_{p,v}]-\delta
\ge\E_\gamma[\sgn(p)]-\gamma(E_v^c)-\delta.
\end{align*}
Only $\gamma(E_v^c)\le\etadir$ is needed; no probability estimate for $E_v^c$ under $\mu$ is used.
\end{proof}

\section{Main lower bounds}
\label{sec:results}

\begin{figure}[t]
  \centering
  \begin{tikzpicture}[
  node distance=0pt,
  box/.style={draw=PaperAccent, rounded corners=1.5pt, fill=PaperAccentPale,
    align=center, font=\scriptsize\sffamily, inner sep=3pt, text width=2.65cm, minimum height=1.05cm},
  side/.style={draw=PaperNavigation, rounded corners=1.5pt, fill=PaperNavigationLight,
    align=center, font=\scriptsize\sffamily, inner sep=3pt, text width=2.65cm, minimum height=1.05cm},
  head/.style={font=\scriptsize\sffamily\bfseries,text=PaperAccentDark},
  arr/.style={-{Latex[length=1.7mm]},line width=0.6pt,draw=PaperAccentDark},
  charrow/.style={-{Latex[length=1.7mm]},line width=0.6pt,draw=PaperNavigation},
  garr/.style={-{Latex[length=1.7mm]},line width=0.65pt,draw=PaperGold,densely dashed}
]
\node[head,anchor=west] at (-1.35,3.35) {(a) Dependencies};
\node[box] (ac) at (0,2.35) {Anti-concentration\\[-1pt] slow growth of $\nabla^tp$};
\node[box] (proj) at (0,0.85) {Spherical projection\\[-1pt] $d^{-t/4}$, sharp at $t=2$};
\node[box] (cut) at (3.65,1.60) {Gevrey cutoff\\[-1pt] $\Cder=1072$, $\ksrc=7/3$};
\node[box] (reg) at (3.65,0.10) {Regular direction\\[-1pt] $\cdir=32$, $\etadir=0.05$};
\node[box] (mm) at (7.3,0.10) {Moment--Markov step\\[-1pt] one-step replacement};
\node[side] (cs) at (7.3,2.35) {Chi-square step\\[-1pt] one-step replacement};
\node[box] (thm) at (10.80,0.10) {Main lower bound\\[-1pt] $E_0-\varepsilon$; $1/4-c$\\[-2pt] {\tiny(\Cref{thm:main}, \Cref{cor:conservative})}};
\node[side] (prop) at (10.80,2.35) {Chi-square bound\\[-1pt] even $E_\chi-\varepsilon$\\[-1pt] odd $E_\chi-\beta/2-\varepsilon$\\[-2pt] {\tiny(\Cref{prop:chisq-route})}};
\draw[arr] (ac.east) -- (reg.west);
\draw[arr] (proj.east) -- (reg.west);
\draw[arr] (cut.east) -- (mm.west);
\draw[charrow] (cut.east) -- (cs.west);
\draw[arr] (reg.east) -- (mm.west);
\draw[charrow] (reg.east) -- (cs.west);
\coordinate (sandleft) at ($(reg.south)+(0,-0.16)$);
\coordinate (sandright) at ($(thm.east)+(0.95,0)$);
\draw[garr] (reg.south) -- (sandleft) -- ($(sandleft -| sandright)$) -- (sandright);
\draw[garr] (sandright) -- ($(prop.east -| sandright)$) -- (prop.east);
\draw[garr] (sandright) -- (thm.east);

\draw[charrow] (cs.east) -- (prop.west);
\draw[arr] (mm.east) -- (thm.west);

\draw[PaperRule,line width=0.6pt] (-1.45,-1.00) -- (13.70,-1.00);
\begin{scope}[yshift=-0.38cm]
\node[head,anchor=west] at (0,-1.02) {(b) Exponent budget at $\rho=0.10$, $\alpha=0.00625$};
\node[font=\scriptsize\sffamily,text=PaperAccentDark,anchor=east] at (-0.25,-1.72) {Moment--Markov};
\node[font=\scriptsize\sffamily,text=PaperNavigation,anchor=east] at (-0.25,-2.48) {Chi-square, even $m$};
\node[font=\scriptsize\sffamily,text=PaperAccentDark,anchor=east] at (-0.25,-3.50) {Chi-square, odd $m$};
\filldraw[fill=PaperAccentPale,draw=PaperAccent,line width=0.6pt] (0,-2.02) rectangle (9.4791667,-1.42);
\filldraw[fill=PaperGold,draw=PaperGold,line width=0.6pt] (9.4791667,-2.02) rectangle (9.6416667,-1.42);
\filldraw[fill=PaperDefinitionLight,draw=PaperCitation,line width=0.6pt] (9.6416667,-2.02) rectangle (10.40,-1.42);
\filldraw[fill=PaperRule,draw=PaperMutedInk,line width=0.6pt] (10.40,-2.02) rectangle (13.00,-1.42);
\node[font=\scriptsize,text=PaperAccentDark] at (4.72,-1.72) {$E_0\approx0.182292$};
\filldraw[fill=PaperNavigationLight,draw=PaperNavigation,line width=0.6pt] (0,-2.78) rectangle (9.6416667,-2.18);
\filldraw[fill=PaperDefinitionLight,draw=PaperCitation,line width=0.6pt] (9.6416667,-2.78) rectangle (10.40,-2.18);
\filldraw[fill=PaperRule,draw=PaperMutedInk,line width=0.6pt] (10.40,-2.78) rectangle (13.00,-2.18);
\node[font=\scriptsize,text=PaperNavigation] at (4.82,-2.48) {$E_\chi\approx0.185417$};
\filldraw[fill=PaperAccentPale,draw=PaperAccent,line width=0.6pt] (0,-3.80) rectangle (9.4791667,-3.20);
\filldraw[fill=PaperGold,draw=PaperGold,line width=0.6pt] (9.4791667,-3.80) rectangle (9.6416667,-3.20);
\filldraw[fill=PaperDefinitionLight,draw=PaperCitation,line width=0.6pt] (9.6416667,-3.80) rectangle (10.40,-3.20);
\filldraw[fill=PaperRule,draw=PaperMutedInk,line width=0.6pt] (10.40,-3.80) rectangle (13.00,-3.20);
\node[font=\scriptsize,text=PaperAccentDark] at (4.72,-3.50) {$E_\chi-\beta/2\approx0.182292$};
\draw[PaperMutedInk,line width=0.55pt] (0,-3.86) -- (13.00,-3.86);
\foreach \xx/\val in {0/0,2.60/0.05,5.20/0.10,7.80/0.15,10.40/0.20,13.00/0.25} {
  \draw[PaperRule,line width=0.35pt] (\xx,-1.60) -- (\xx,-3.86);
  \node[font=\tiny\sffamily,text=PaperMutedInk,anchor=north] at (\xx,-3.90) {$\val$};
}
\draw[PaperDraft,line width=0.85pt,densely dashed] (13.00,-1.42) -- (13.00,-3.80);
\node[font=\tiny\sffamily,text=PaperDraft,anchor=east] at (13.00,-1.14) {$1/4$ projection ceiling};
\node[font=\tiny\sffamily,text=PaperMutedInk,anchor=west] (kg) at (9.55,-4.38) {slack $-\rho/2$};
\node[font=\tiny\sffamily,text=PaperMutedInk,anchor=west] (kc) at (4.25,-4.38) {derivative cost $-\ksrc\alpha$};
\node[font=\tiny\sffamily,text=PaperMutedInk,anchor=west] (km) at (0.55,-4.38) {Markov $-\alpha/2$; odd $-\beta/2$};
\fill[PaperRule] ([xshift=-2.6mm,yshift=-0.5mm]kg.west) rectangle ++(1.7mm,1.7mm);
\fill[PaperDefinitionLight,draw=PaperCitation,line width=0.4pt] ([xshift=-2.6mm,yshift=-0.5mm]kc.west) rectangle ++(1.7mm,1.7mm);
\fill[PaperGold] ([xshift=-2.6mm,yshift=-0.5mm]km.west) rectangle ++(1.7mm,1.7mm);
\end{scope}
\end{tikzpicture}
  \caption{Proof dependencies and the exponent budget at $\rho=0.10$ and $\alpha=0.00625$: Prussian blue is Moment--Markov (\Cref{thm:main,cor:conservative}), Mingjing blue chi-square (\Cref{prop:chisq-route}), and dashed gold the shared sandwich. Panel~(b) separates the slack $-\rho/2$ (gray), derivative cost $-\ksrc\alpha$ (pale green), and Markov penalty $-\alpha/2$ (gold); the odd-order bar at $\beta=\alpha$ replaces the Markov penalty by $\beta/2$ and so has the length of $E_0$. The dashed terracotta line is the $1/4$ projection ceiling; the low-degree and statistical-query exponent $1/2$ (\Cref{rem:ldlr-comparison}) lies off the right edge.}
  \label{fig:dependency-exponent-budget}
\end{figure}
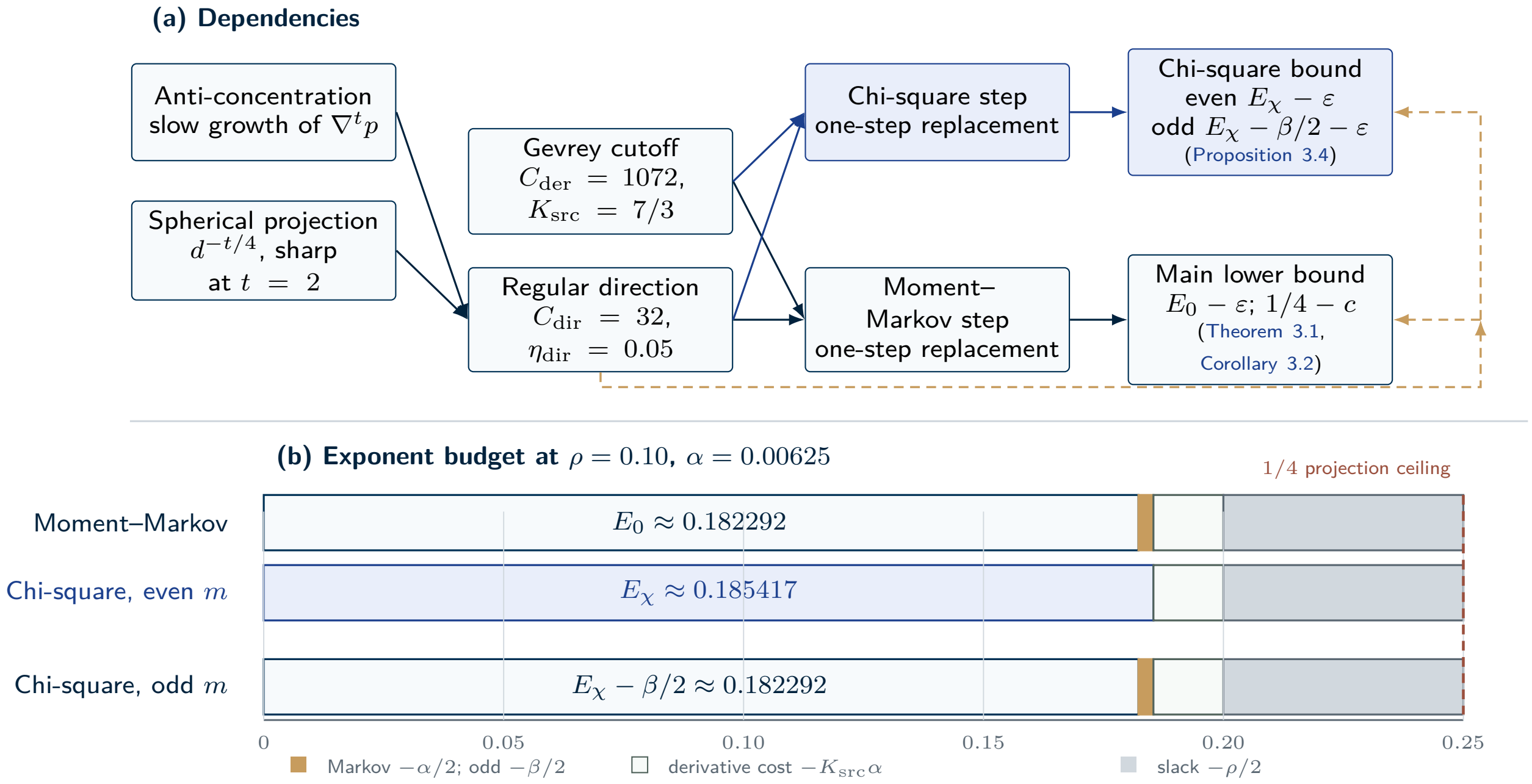

Throughout this section $\Cder=1072$ and $\ksrc=7/3$. For $\rho\in(0,1/4)$ and $\alpha\in(0,\rho/8)$, define
\[
E_0(\rho,\alpha)\coloneqq\frac14-\frac\rho2-\left(\ksrc+\frac12\right)\alpha,
\qquad
E_\chi(\rho,\alpha)\coloneqq\frac14-\frac\rho2-\ksrc\,\alpha.
\]
\Cref{fig:dependency-exponent-budget} summarizes the dependencies and the exponent budget.

\subsection{The moment--Markov bound: arbitrary even-order components}
\label{sub:moment-markov-bound}
The first bound uses no likelihood ratio: everything is controlled by the single matched moment and a Markov tail. It is the bound that \Cref{cor:conservative} turns into the single-slack form.

\begin{theorem}[Moment--Markov PTF lower bound]
\label{thm:main}
Suppose the following conditions hold.
\begin{itemize}
  \item $\rho\in(0,1/4)$, $\alpha\in(0,\rho/8)$, and $\varepsilon>0$ satisfy $E_0(\rho,\alpha)>\varepsilon$;
  \item the ambient dimension satisfies
  \begin{equation}
  \label{eq:d0-main}
  d\ge d_0(\rho,\alpha,\varepsilon)
  \coloneqq\max\bigl\{(60(e^4-1))^{2/\varepsilon},\;640^{8/(\rho-8\alpha)},\;\bigl(\Cder\,2^{\ksrc}\sqrt{200}\bigr)^{2/\varepsilon}\bigr\};
  \end{equation}
  \item $m\ge2$ is even with $m\le d^\alpha$, $k\ge1$ satisfies $k\le d^\alpha$, and $n\ge1$ satisfies $n\le d^{(E_0(\rho,\alpha)-\varepsilon)m}$;
  \item $\Acomp$ is a probability law on $\R$ matching the first $m$ moments of $\G$. Neither $\Acomp\ll\G$ nor finite $\chisq$ divergence is assumed.
\end{itemize}
Then every polynomial $p:(\R^d)^n\to\R$ of degree at most $k$ satisfies $\Adv_{\Acomp,n}(p)\le0.11$.
\end{theorem}

The proof is in \Cref{sub:moment-markov-proofs}.

\begin{corollary}[Single-slack form]
\label{cor:conservative}
Let $c\in(0,1/4)$ and set
\begin{equation}
\label{eq:cor-allocation}
\rho_c\coloneqq\frac{c(55-28c)}{48},\qquad \alpha_c\coloneqq\frac c8,\qquad \varepsilon_c\coloneqq\frac{7c(1+4c)}{96}.
\end{equation}
Suppose $d\ge d_0(\rho_c,\alpha_c,\varepsilon_c)$ from \eqref{eq:d0-main}, that:
\begin{itemize}
  \item $m\ge2$ is even and $k\ge1$ is an integer with $m,k\le d^{c/8}$;
  \item $\Acomp$ matches the first $m$ moments of $\G$, and $n\le d^{(1/4-c)m}$.
\end{itemize}
Then every polynomial $p:(\R^d)^n\to\R$ of degree at most $k$ satisfies $\Adv_{\Acomp,n}(p)\le0.11$.
\end{corollary}

\begin{proof}
Write $\rho=\rho_c$, $\alpha=\alpha_c$, and $\varepsilon=\varepsilon_c$. The function $x\mapsto x(55-28x)/48$ has derivative $(55-56x)/48\ge41/48>0$ on $(0,1/4)$ and equals $1/4$ at $x=1/4$, so $0<c<\rho<1/4$ and $\alpha=c/8<\rho/8$; clearly $\varepsilon>0$. Since $\ksrc+\frac12=\frac{17}6$,
\[
\frac{\rho}2+\Bigl(\ksrc+\frac12\Bigr)\alpha+\varepsilon
=\frac{55c-28c^2}{96}+\frac{34c}{96}+\frac{7c+28c^2}{96}
=\frac{96c}{96}=c ,
\]
so $E_0(\rho,\alpha)-\varepsilon=1/4-c>0$ and \Cref{thm:main} gives the claim.
\end{proof}

\begin{remark}[The constant $8$ is the smallest possible]
\label{rem:cstar-eight}
In any specialization of \Cref{thm:main} giving $n\le d^{(1/4-c)m}$ for $k,m\le d^{c/C}$ for all $c<1/4$, $\alpha=c/C<\rho/8$ and $\rho<1/4$ force $c/C<1/32$, so $C\ge8$. The price: at \eqref{eq:cor-allocation}, $\rho-8\alpha=c(7-28c)/48$, so the second term of \eqref{eq:d0-main} is $640^{384/(c(7-28c))}$. The bound uses only $\alpha<\rho/8$ and $\rho<1/4$ (spherical projection and Gaussian anti-concentration), not the cutoff; a Gevrey-$(1+1/\gamma)$ cutoff (\Cref{sec:discussion}) lowers $\ksrc$ but leaves $C=8$.
\end{remark}

\subsection{The chi-square bound: even and odd orders}
\label{sub:chisq-bound}
\begin{proposition}[Chi-square PTF lower bound]
\label{prop:chisq-route}
Fix $\rho\in(0,1/4)$, $\alpha\in(0,\rho/8)$, and $\varepsilon>0$, and set $\etr\coloneqq1/4-3\rho/4$. Suppose $d\ge D_\chi(\rho,\alpha,\varepsilon)$, where
\begin{align}
D_\chi(\rho,\alpha,\varepsilon)
\coloneqq\max\Bigl\{&
16,\;2^{1/\etr},\;(60(e^4-1))^{4/\rho},\;640^{8/(\rho-8\alpha)},\;
(128/(2\etr-\alpha))^{2/(2\etr-\alpha)},\nonumber\\
&(\Cder2^{\ksrc}\sqrt{40})^{1/\varepsilon},\;
\bigl(64(\log(\Cder2^{\ksrc})+1/4)/(2\etr-\alpha)\bigr)^{2/(2\etr-\alpha)}
\Bigr\}.
\label{eq:d0-chi-statement}
\end{align}
Let $k\ge1$ satisfy $k\le d^\alpha$, and let $\Acomp\ll\G$ satisfy $\chisq(\Acomp\|\G)\le B<\infty$.
\begin{itemize}
  \item \textbf{Part 1 (Even order).} Suppose $E_\chi(\rho,\alpha)>\varepsilon$, $m\ge2$ is even with $m\le d^\alpha$, $\Acomp$ matches the first $m$ moments of $\G$, and
  \begin{equation}
  \label{eq:chisq-budget}
  \log(1+B)\le\frac1{16}d^{2\etr}.
  \end{equation}
  Then every integer $n\ge1$ with $n\le d^{(E_\chi(\rho,\alpha)-\varepsilon)m}$ and every polynomial $p$ of degree at most $k$ satisfy $\Adv_{\Acomp,n}(p)\le0.11$.
  \item \textbf{Part 2 (Odd order).} Suppose $\beta>0$ satisfies $E_\chi(\rho,\alpha)-\beta/2>\varepsilon$, $m\ge3$ is odd with $m\le d^\alpha$, $\Acomp$ matches the first $m$ moments of $\G$, and $\log(1+B)\le\beta m\log d$. Then every $n\ge1$ with $n\le d^{(E_\chi(\rho,\alpha)-\beta/2-\varepsilon)m}$ and every polynomial $p$ of degree at most $k$ satisfy $\Adv_{\Acomp,n}(p)\le0.11$.
\end{itemize}
For $B>0$ the budget means $d\ge(1+B)^{1/(\beta m)}$ ($\beta=0$ forces $\Acomp=\G$); see \Cref{sub:proof-chisq-route}.
\end{proposition}

\subsection{What the chi-square promise buys}
\label{sub:comparing-bounds}
\begin{remark}[The size and parity of the chi-square gain]
\label{rem:no-gain}
At identical $(\rho,\alpha,\varepsilon)$, the even-order gain is $E_\chi-E_0=\alpha/2$, leaving the leading $1/4$ unchanged. Letting $\rho\downarrow8\alpha$ approaches $E_\chi=1/4-(\ksrc+4)\alpha=1/4-19\alpha/3$ for this mollifier, without evaluating the optimal slack of \citet{diakonikolas2025ptfngca}. For odd $m$, Part~2 must be compared with Part~1 at the even order $m-1$, not with \Cref{thm:main}: the hypotheses of Part~2 imply the budget \eqref{eq:chisq-budget} (\Cref{sub:proof-chisq-route}), so Part~1 is available at $m-1$.
\end{remark}

\begin{table}[t]
  \centering
  \caption{The earlier bound in the same single-slack form and the three bounds of this paper, all with $\ksrc=7/3$ and $\Cder=1072$, $k,m\le d^\alpha$ for $\alpha<\rho/8$, and a component matching the first $m$ moments of $\G$; each row also needs its positive sample exponent, listed in the text. The witnesses are \Cref{prop:constant-tv-component} and \Cref{prop:chebyshev-sign-component}; the odd-order bound is compared with the even-order ones in \Cref{rem:no-gain}.}
  \label{tab:comparison-overview}
  \small
  \begin{tabular}{@{}>{\raggedright\arraybackslash}p{0.24\linewidth}>{\raggedright\arraybackslash}p{0.12\linewidth}>{\raggedright\arraybackslash}p{0.21\linewidth}>{\raggedright\arraybackslash}p{0.35\linewidth}@{}}
    \toprule
    Bound & Parity of $m$ & Sample exponent & Hypothesis on $\Acomp$; tail radius; explicit witness \\
    \midrule
    \citet{diakonikolas2025ptfngca}, Thm.~1.6
      & even, $m\ge2$
      & $1/4-c$
      & None; truncated replacement, budget $k,m\le d^{c/C^*}$ with $C^*$ unspecified. \\
    Moment--Markov (\cref{thm:main})
      & even, $m\ge2$
      & $E_0(\rho,\alpha)-\varepsilon$
      & None; Markov at $R=d^{1/4-\rho/2-\varepsilon/2}$; any moment-matching $\Acomp$. \\
    Chi-square (\cref{prop:chisq-route}, Part~1)
      & even, $m\ge2$
      & $E_\chi(\rho,\alpha)-\varepsilon$
      & $\Acomp\ll\G$, $\log(1+B)\le d^{2\etr}/16$; Gaussian tail at $R=d^{\etr}$; witnesses $q_m$ ($m\ge30$) and $a_m^*$. \\
    Chi-square (\cref{prop:chisq-route}, Part~2)
      & odd, $m\ge3$
      & $E_\chi(\rho,\alpha)-\beta/2-\varepsilon$
      & $\Acomp\ll\G$, $\log(1+B)\le\beta m\log d$; Gaussian tail at $R=d^{\etr}$; witness $a_m^*$, $B<0.22$. \\
    \bottomrule
  \end{tabular}
\end{table}

\Cref{tab:comparison-overview} collects the three bounds. At $\rho=0.10$, $\alpha=\rho/16$, and $\varepsilon=0.00625$ the sample exponents are $169/960$ for \Cref{thm:main} and $43/240$ for Part~1 of \Cref{prop:chisq-route}, and the threshold \eqref{eq:d0-main} exceeds $10^{1562}$ through its third term. For odd $m$, discarding the $m$-th moment leaves the bound $n\le d^{(E_\chi-\varepsilon)(m-1)}$ of Part~1. Part~2 gives the larger bound exactly when $\beta/2<\tfrac{E_\chi-\varepsilon}{m}$, the two coincide at equality, and the bound with the $m$-th moment discarded is larger above it. Since $\log(1+B)\le\beta m\log d$, this holds in particular whenever $1+B<d^{2(E_\chi-\varepsilon)}$. In the other direction, if $\beta/2<(E_\chi-\varepsilon)/m$ then $\log(1+B)\le\beta m\log d<2(E_\chi-\varepsilon)\log d<\tfrac12\log d$, because $E_\chi<1/4$; so Part~2 can be the larger bound only if $1+B<\sqrt d$, whatever $m$ is. Against \Cref{thm:main} the condition would be the weaker $\beta/2<\tfrac{\alpha}{2}+\tfrac{E_0-\varepsilon}{m}$: between the two thresholds Part~2 improves on \Cref{thm:main} but not on discarding the $m$-th moment. \Cref{sub:witness-families} exhibits a family with $B<0.22$ at every order, on which Part~2 applies for every $\beta>0$, hence with an arbitrarily small loss $\beta/2$ (\Cref{rem:chebyshev-odd-order}).

\subsection{A single-slack bound at every parity}
\label{sub:witness-families}
An explicit family, proved in \Cref{app:component-family}, meets every hypothesis at every parity and stays a fixed total-variation distance from $\G$.

\begin{proposition}[Constant-TV, bounded-chi-square component at every order]
\label{prop:chebyshev-sign-component}
For every integer $m\ge1$, let $U_{m+1}$ be the Chebyshev polynomial of the second kind, with $U_{m+1}(\cos\theta)=\sin((m+2)\theta)/\sin\theta$ on $(0,\pi)$, so $\Sign(U_{m+1}(x/2))=\Sign(\sin((m+2)\theta))$ at $x=2\cos\theta$, and define the Lebesgue density $a_m^*(x)\coloneqq\varphi(x)+\varphi(2)\,\Sign\!\bigl(U_{m+1}(x/2)\bigr)\1_{[-2,2]}(x)$, with the bipolar sign ($\Sign\in\{-1,1\}$) chosen arbitrarily at the finitely many zeros. Then $a_m^*$ is a probability density with all moments finite that matches the first $m$ moments of $\G$, and
\[
\TV(a_m^*,\G)=2\varphi(2)=\sqrt{2/\pi}\,e^{-2}>1/10,
\qquad
\chisq(a_m^*\|\G)\le4\varphi(2)<0.22 .
\]
\end{proposition}

\begin{corollary}[Single-slack bound at every parity]
\label{cor:every-parity}
Let $c\in(0,1/4)$, let $(\rho_c,\alpha_c,\varepsilon_c)$ be as in \eqref{eq:cor-allocation}, let $\Acomp$ match the first $m$ moments of $\G$ with $m\ge2$, and suppose $m,k\le d^{c/8}$ and $n\le d^{(1/4-c)m}$. If $m$ is even, suppose $d\ge d_0(\rho_c,\alpha_c,\varepsilon_c)$. If $m$ is odd, suppose $\Acomp\ll\G$ has $\chisq(\Acomp\|\G)\le B$ and
\[
d\ge\max\bigl\{D_\chi(\rho_c,\alpha_c,\varepsilon_c),\,(1+B)^{8/(cm)}\bigr\}.
\]
Then every polynomial $p:(\R^d)^n\to\R$ of degree at most $k$ satisfies $\Adv_{\Acomp,n}(p)\le0.11$. For the Chebyshev-sign law $\Acomp=a_m^*$ one may take $B=0.22$ (\Cref{prop:chebyshev-sign-component}), so the odd-order threshold is $(1.22)^{8/(cm)}$ for a component at total-variation distance $2\varphi(2)>1/10$ from $\G$.
\end{corollary}

\begin{proof}
The even case is \Cref{cor:conservative}. For odd $m$, the budget $\log(1+B)\le\beta m\log d$ holds with $\beta=\alpha_c=c/8$ once $d\ge(1+B)^{1/(\beta m)}=(1+B)^{8/(cm)}$. At these parameters $E_\chi(\rho_c,\alpha_c)-\varepsilon_c=\tfrac14-\tfrac{15}{16}c$, so Part~2 of \Cref{prop:chisq-route} applies with exponent $E_\chi-\beta/2-\varepsilon_c=\tfrac14-c>0$. This exponent exceeds the even-order exponent $(E_\chi-\varepsilon_c)(m-1)$ at order $m-1$ exactly when $c<4/(m+15)$; \Cref{rem:chebyshev-odd-order} records the tradeoff in $\beta$.
\end{proof}

\subsection{Why the leading exponent is one quarter}
\label{sub:leading-exponent}
\begin{remark}[Why the leading $1/4$ is intrinsic to this mollifier]
\label{prop:radial-quadratic-sharpness}
For $n=1$ and $p(x)=\norm{x}_2^2$ on $\R^d$, the Hessian is $2I_d$, of Frobenius norm $2\sqrt d$, and the second directional derivative in any unit direction $v$ is $\inner{v^{\otimes2}}{2I_d}=2$. Hence $\fnorm{p^{[2],v}(x)}/\fnorm{\nabla^2p(x)}=d^{-1/2}=d^{-2/4}$ for every $x$ and $v$: the projection rate $d^{-t/4}$ is attained at $t=2$, not merely bounded by it. Keeping the cutoff arguments nontrivial on the regular event therefore requires $c_g<1/2$, so the interior Taylor remainder scales as $d^{-c_gm/2}$. A larger leading exponent thus requires a different mollifier or projection analysis; a sharper scalar tail estimate cannot change this term.
\end{remark}

\begin{remark}[What a chi-square promise changes]
\label{rem:ldlr-comparison}
Bounded $\chisq(\Acomp\|\G)$ is the regime in which the low-degree and statistical-query bounds of \citet{diakonikolas2025ptfngca} (their Theorems~D.1 and~D.3) have exponent $(m+1)(1/2-c')$ at either parity, the divergence entering only as a factor. Inside the mollifier the same promise only removes the Markov penalty $\alpha/2$ and admits odd orders (\Cref{prop:chisq-route}): the leading $1/4$ is lost at the order-two projection, before any tail estimate enters, so no promise on $\Acomp$ alone recovers it in this architecture. Their Theorem~C.1 shows $1/4$ tight for a worst-case moment-matching component and asks whether structure beyond moment matching helps; for a chi-square promise, \Cref{prop:radial-quadratic-sharpness} answers negatively for this architecture alone; it is not a lower bound against other methods.
\end{remark}

\section{The untruncated scalar replacement}
\label{sec:proof-idea}

Fix $v\in\sphere^{d-1}$, $i\in[n]$, and $h\in\{h_{p,v},h_{-p,v}\}$ at $c_g=1/2-\rho$. Let $X^{(1)},\ldots,X^{(i-1)}\sim\hidden$ and $Y^{(i+1)},\ldots,Y^{(n)}\sim\Gd$ be mutually independent, and let $\bar Y^{(i)}\sim\mathcal{N}(0,\Pi_v)$ be independent of them. Write $\mathcal F_i$ for the generated sigma-field and define the scalar slice
\[
H_i(\xi)
\coloneqq h\bigl(X^{(1)},\ldots,X^{(i-1)},\bar Y^{(i)}+\xi v,Y^{(i+1)},\ldots,Y^{(n)}\bigr)\in[0,1].
\]
For a radius $R\ge2$, let $\mathcal G_i$ be the set of $\mathcal F_i$-outcomes satisfying \Cref{prop:source-pointwise-contract}(i) on $I=[-R,R]$. The condition in \Cref{prop:source-pointwise-contract}(i) is stated in polynomial form without denominators, so $\mathcal G_i=\{\min_{\xi\in I}f(\cdot,\xi)\le0\}$ for the continuous $f(\omega,\xi)\coloneqq\max_{1\le r\le k}\bigl(\fnorm{p^{[r],v}(\xi)}^2-3d^{-c_gr}p(\xi)^2\bigr)$; the minimum over the compact $I$ is continuous in $\omega$, so $\mathcal G_i$ is closed and $\mathcal F_i$-measurable. On $\mathcal G_i$, define
\[
T_i(\xi)\coloneqq\sum_{t=0}^{m-1}\frac{H_i^{(t)}(0)}{t!}\xi^t.
\]
Its coefficients are $\mathcal F_i$-measurable. If $\Acomp$ matches the first $m$ moments of $\G$, then, with $\xi\sim\Acomp$ (respectively $\xi\sim\G$) drawn independently of $\mathcal F_i$, so that $\bar Y^{(i)}+\xi v\sim\hidden$ (respectively $\Gd$),
\begin{equation}
\label{eq:untruncated-cancel}
\E_{\Acomp}[T_i(\xi)\mid\mathcal F_i]
=\E_{\G}[T_i(\xi)\mid\mathcal F_i]
\end{equation}
on $\mathcal G_i$, without truncation or absolute continuity. Subtracting this identity gives
\begin{align}
&\E_{\Acomp}[H_i\mid\mathcal F_i]-\E_{\G}[H_i\mid\mathcal F_i]\nonumber\\
&\qquad=(\E_{\Acomp}-\E_{\G})\bigl[(H_i-T_i)\1_{|\xi|\le R}\mid\mathcal F_i\bigr]\nonumber\\
&\qquad\quad+(\E_{\Acomp}-\E_{\G})\bigl[H_i\1_{|\xi|>R}\mid\mathcal F_i\bigr]
-(\E_{\Acomp}-\E_{\G})\bigl[T_i\1_{|\xi|>R}\mid\mathcal F_i\bigr].
\label{eq:three-term-split}
\end{align}

\begin{figure}[t]
  \centering
  \begin{tikzpicture}[
  box/.style={draw=PaperAccent, rounded corners=1.5pt, fill=PaperAccentPale,
    align=center, font=\scriptsize\sffamily, inner sep=5pt, text width=2.55cm},
  side/.style={draw=PaperNavigation, rounded corners=1.5pt, fill=PaperNavigationLight,
    align=center, font=\scriptsize\sffamily, inner sep=5pt, text width=2.65cm},
  gold/.style={draw=PaperGold, rounded corners=1.5pt, fill=PaperDefinitionLight,
    align=center, font=\scriptsize\sffamily, inner sep=5pt, text width=2.65cm},
  arrow/.style={-{Latex[length=1.8mm]}, line width=0.65pt, draw=PaperAccentDark},
  charrow/.style={-{Latex[length=1.8mm]}, line width=0.65pt, draw=PaperNavigation},
  garrow/.style={-{Latex[length=1.8mm]}, line width=0.65pt, draw=PaperGold, densely dashed}
]
\node[box, text width=1.65cm] (cond) at (0,1.65) {Condition on $\mathcal F_i$};
\node[box] (good) at (3.75,2.85) {Well-behaved $\mathcal G_i$\\[-1pt] $H_i\in C^\infty([-R,R])$};
\node[side] (bad) at (3.75,0.45) {Vanishing $\mathcal G_i^c$\\[-1pt] $H_i=0$ on $[-R,R]$};
\node[box] (cancel) at (7.05,2.85) {Cancel $T_i$ at $0$\\[-1pt] untruncated};
\node[box, text width=2.65cm] (inside) at (10.75,2.85) {Interior $|\xi|\le R$\\[-1pt] $\Cder^m(k+m)^{\ksrc m}$\\[-1pt] $\times d^{-(1/4-\rho/2)m}$\\[-1pt] {\tiny odd $m$: also $\sqrt{B+1}$}};
\node[gold] (markov) at (10.75,1.35) {Markov tail\\[-1pt] $O(m^{m/2}R^{-m})$};
\node[side] (chisq) at (10.75,-0.75) {Chi-square tail\\[-1pt] $\sqrt{B+1}e^{-R^2/8}$};
\node[box, text width=1.95cm] (tele) at (14.15,1.20) {Telescope and sandwich\\[-1pt] $n$ steps};
\coordinate (fork) at (1.65,1.65);
\coordinate (split) at (8.95,2.85);
\coordinate (extjoin) at (8.95,0.45);
\coordinate (join) at (12.95,1.20);
\draw[arrow] (cond.east) -- (fork);
\draw[arrow] (fork) |- (good.west);
\draw[charrow] (fork) |- (bad.west);
\draw[arrow] (good.east) -- (cancel.west);
\draw[arrow] (cancel.east) -- (inside.west);
\fill[PaperAccentDark] (split) circle (1.2pt);
\draw[arrow] (split) -- (extjoin);
\draw[charrow] (bad.east) -- (extjoin);
\fill[PaperInk] (extjoin) circle (1.6pt);
\draw[garrow] (extjoin) |- (markov.west);
\draw[charrow] (extjoin) |- (chisq.west);
\draw[line width=0.65pt,draw=PaperAccentDark] (inside.east) -| (join);
\draw[garrow] (markov.east) -- (join);
\draw[charrow] (chisq.east) -| (join);
\draw[arrow] (join) -- (tele.west);
\node[font=\scriptsize\sffamily,text=PaperMutedInk,anchor=east] at (8.75,0.28) {exterior $|\xi|>R$};
\end{tikzpicture}
  \caption{One-step replacement conditioned on $\mathcal F_i$. Prussian-blue arrows trace the well-behaved branch, whose exterior terms are the two exterior terms of~\eqref{eq:three-term-split}; Mingjing-blue arrows trace the vanishing branch, where only $H_i\mathbf 1_{|\xi|>R}$ remains, and the chi-square tail. The interior display is the even-order bound; odd $m$ adds $\sqrt{B+1}$ on that term only. The dashed gold route is the alternative Markov tail $O(m^{m/2}R^{-m})$, with the $\alpha/2$ exponent loss.}
  \label{fig:replacement-mechanism}
\end{figure}
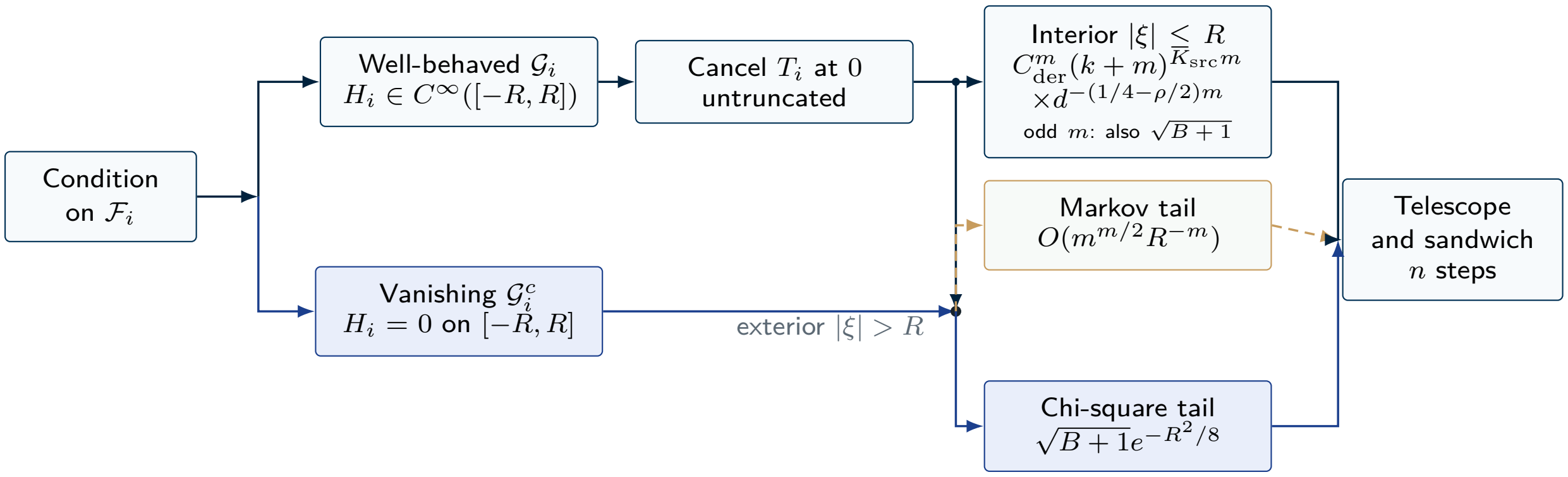

\subsection{Untruncated replacement and proof of the main theorem}
\label{sub:moment-markov-proofs}

\Cref{fig:replacement-mechanism} separates cancellation, exact on the well-behaved branch, from the exterior tail estimate. We prove the moment--Markov version first.

\begin{lemma}[Moment--Markov one-step replacement]
\label{lem:main-replacement-interface}
Let $d,n,k\ge1$ be integers, let $m\ge2$ be even, let $p:(\R^d)^n\to\R$ have degree at most $k$, and fix $v\in\sphere^{d-1}$, $i\in[n]$, and $h\in\{h_{p,v},h_{-p,v}\}$ at $c_g=1/2-\rho$ with $\rho\in(0,1/4)$. Let $\varepsilon\in(0,1/4-\rho/2)$ and set $c_t\coloneqq1/4-\rho/2-\varepsilon/2$ and $R\coloneqq d^{c_t}$. Suppose $\Acomp$ matches the first $m$ moments of $\G$ and $d\ge(60(e^4-1))^{2/\varepsilon}$. Then, on every $\mathcal F_i$-outcome,
\begin{equation}
\label{eq:markov-onestep}
\abs[\big]{\E_{\Acomp}[H_i\mid\mathcal F_i]-\E_{\G}[H_i\mid\mathcal F_i]}
\le10\Cder^m(k+m)^{\ksrc m}m^{m/2}d^{-c_tm}.
\end{equation}
\end{lemma}

\begin{proof}
Set $\Delta=c_g/2-c_t=\varepsilon/2$. Then $d\ge d_{\mathrm{loc}}(\Delta)$, so \Cref{prop:source-pointwise-contract} applies. Also $c_t>\varepsilon/2$, hence $R>d^{\varepsilon/2}\ge60(e^4-1)>3215>2$. Since $m$ is even, $\E_{\Acomp}[\xi^m]=\E_{\G}[\xi^m]=(m-1)!!\le m^{m/2}$. For $|\xi|>R$ and $0\le t\le m$, $|\xi|^t\le|\xi|^m/R^{m-t}$.

On $\mathcal G_i^c$, $H_i=0$ on $[-R,R]$. Since $0\le H_i\le1$, Markov's inequality gives a gap of at most $2(m-1)!!R^{-m}\le2m^{m/2}d^{-c_tm}$.

On $\mathcal G_i$, use \eqref{eq:three-term-split}. Taylor's theorem and \eqref{eq:source-all-order-contract} give $\abs{H_i(\xi)-T_i(\xi)}\le \Cder^m(k+m)^{\ksrc m}d^{-c_gm/2}|\xi|^m/m!$ for $|\xi|\le R$.
Since $2(m-1)!!/m!\le1$ and $c_g/2=1/4-\rho/2$, the interior difference is at most $\Cder^m(k+m)^{\ksrc m}d^{-(1/4-\rho/2)m}$. The exterior test term is at most $2m^{m/2}d^{-c_tm}$ by Markov. For the polynomial tail,
\begin{align*}
\abs[\big]{(\E_{\Acomp}-\E_{\G})[T_i\1_{|\xi|>R}\mid\mathcal F_i]}
&\le\sum_{t=0}^{m-1}\frac{\Cder^t(k+t)^{\ksrc t}d^{-c_gt/2}}{t!}
  \frac{2(m-1)!!}{R^{m-t}}\\
&\le2m^{m/2}d^{-c_tm}
  \sum_{t=0}^{m-1}\frac{\Cder^t(k+m)^{\ksrc t}}{t!}\\
&\le2e\Cder^m(k+m)^{\ksrc m}m^{m/2}d^{-c_tm},
\end{align*}
where $d^{-c_gt/2}R^t=d^{-\Delta t}\le1$ and $\Cder^t(k+t)^{\ksrc t}\le\Cder^m(k+m)^{\ksrc m}$. Since $d^{-(1/4-\rho/2)m}\le d^{-c_tm}$ and $m^{m/2}\ge2$, the three contributions sum to at most $(1+2+2e)\Cder^m(k+m)^{\ksrc m}m^{m/2}d^{-c_tm}$, and $1+2+2e<10$.
\end{proof}

Summing over the $n$ hybrid steps and averaging over directions with the same Gaussian sandwich requires no additional assumption on $\Acomp$.

\begin{proof}[Proof of \Cref{thm:main}]
The zero polynomial is trivial. Assume $p\not\equiv0$. Since $\alpha>0$ and $E_0>\varepsilon$, $\varepsilon<1/4-\rho/2$. The first term of \eqref{eq:d0-main} enables \Cref{lem:main-replacement-interface}, and the second gives the degree condition of \Cref{prop:degree-regime}, hence \Cref{lem:renormalized-sandwich}. For fixed $v$, let $Q_j=\hidden^{\otimes j}\otimes\Gd^{\otimes(n-j)}$. For either sign $h$,
\begin{align*}
\E_{Q_n}[h]-\E_{Q_0}[h]
&=\sum_{i=1}^n(\E_{Q_i}[h]-\E_{Q_{i-1}}[h])\\
&=\sum_{i=1}^n\E_{\mathcal F_i}\bigl[\E_{\Acomp}[H_i\mid\mathcal F_i]-\E_{\G}[H_i\mid\mathcal F_i]\bigr].
\end{align*}
Using \eqref{eq:markov-onestep}, $k+m\le2d^\alpha$, and $m\le d^\alpha$, each summand is at most
\[
10\Cder^m(2d^\alpha)^{\ksrc m}(d^\alpha)^{m/2}d^{-c_tm}
=10(\Cder2^{\ksrc})^m d^{-(E_0-\varepsilon/2)m}.
\]
The sum has $n$ summands, so the total mollified gap is at most $n\cdot10(\Cder2^{\ksrc})^m d^{-(E_0-\varepsilon/2)m}$; with $n\le d^{(E_0-\varepsilon)m}$ this is at most $10(\Cder2^{\ksrc}d^{-\varepsilon/2})^m$. The third term of \eqref{eq:d0-main} makes the base at most $1/\sqrt{200}<1$, and $m\ge2$ gives total gap at most $10/200=0.05$ for both signs.

By \Cref{prop:regular-direction}, at least $0.99$ of directions satisfy \eqref{eq:source-direction-contract-display}. On each, \Cref{lem:renormalized-sandwich} with $\delta=0.05$ gives sign gap at most $0.10$. On the remaining $0.01$ fraction, the gap is at most $1$. Averaging over $v$ yields $\Adv_{\Acomp,n}(p)\le0.99\cdot0.10+0.01=0.109<0.11$.
\end{proof}

\subsection{Tail moments of the scalar law}
\label{sub:chisq-replacement-proofs}

The scalar input, proved in \Cref{sub:tail-bounds}, transfers Gaussian tails to $\Acomp$ by Cauchy--Schwarz.

\begin{lemma}[Gaussian and chi-square tail moments]
\label{lem:gaussian-tail-moment}
For every integer $q\ge0$ and every $R\ge2$,
\[
\E_{\G}\bigl[|\xi|^q\1_{|\xi|>R}\bigr]
\le\bigl(4(R+q)\bigr)^q e^{-R^2/2}.
\]
If $\Acomp\ll\G$ and $\chisq(\Acomp\|\G)\le B$, then
\[
\E_{\Acomp}\bigl[|\xi|^q\1_{|\xi|>R}\bigr]
\le\sqrt{B+1}\,\bigl(8(R+q)\bigr)^q e^{-R^2/4}.
\]
\end{lemma}

\subsection{The even-order one-step bound}
\label{sub:one-step-even}

\begin{lemma}[Chi-square one-step replacement, even order]
\label{lem:structured-replacement}
Let $d,n,k\ge1$ be integers, let $m\ge2$ be even, let $p:(\R^d)^n\to\R$ have degree at most $k$, and fix $v\in\sphere^{d-1}$, $i\in[n]$, and $h\in\{h_{p,v},h_{-p,v}\}$ at $c_g=1/2-\rho$ with $\rho\in(0,1/4)$. Set $\etr\coloneqq1/4-3\rho/4$ and $R\coloneqq d^{\etr}$. Suppose $d\ge d_{\mathrm{loc}}(\rho/4)=(60(e^4-1))^{4/\rho}$, $R\ge2$, $R^2\ge32m\log(R+m+2)$, and $\Acomp\ll\G$ matches the first $m$ moments of $\G$ with $\chisq(\Acomp\|\G)\le B<\infty$. Then, on every $\mathcal F_i$-outcome,
\begin{equation}
\label{eq:chisq-onestep-even}
\begin{aligned}
&\abs[\big]{\E_{\Acomp}[H_i\mid\mathcal F_i]-\E_{\G}[H_i\mid\mathcal F_i]}\\
&\qquad\le \underbrace{\Cder^m(k+m)^{\ksrc m}d^{-(1/4-\rho/2)m}}_{\text{interior}}
+\underbrace{\Cder^m(k+m)^{\ksrc m}\sqrt{B+1}\,e^{-R^2/8}}_{\text{exterior}}.
\end{aligned}
\end{equation}
\end{lemma}

\begin{proof}
Here $\Delta=c_g/2-\etr=\rho/4$, so the pointwise derivative bound applies. On the vanishing branch, \Cref{lem:gaussian-tail-moment} at $q=0$ gives at most $2\sqrt{B+1}e^{-R^2/4}$, absorbed by the exterior term.

On the well-behaved branch, use \eqref{eq:three-term-split}. Evenness gives $\E_{\Acomp}[|\xi|^m\1_{|\xi|\le R}]\le(m-1)!!$ with no $\sqrt{B+1}$, and $2(m-1)!!/m!\le1$ gives the interior bound $\Cder^m(k+m)^{\ksrc m}d^{-(1/4-\rho/2)m}$.

For the exterior, $0\le H_i\le1$ and $\Cder^t(k+t)^{\ksrc t}d^{-c_gt/2}\le\Cder^m(k+m)^{\ksrc m}$ for $0\le t\le m-1$, since $\Cder\ge1$, $k+t\le k+m$ and $d^{-c_gt/2}\le1$. Hence
\[
\abs{H_i-T_i}
\le1+\Cder^m(k+m)^{\ksrc m}\sum_{t=0}^{m-1}\frac{|\xi|^t}{t!}
\qquad(|\xi|>R).
\]
By \Cref{lem:gaussian-tail-moment}, each truncated moment under either law is at most $\sqrt{B+1}(8(R+m))^m e^{-R^2/4}$. The constant term contributes at most $2\sqrt{B+1}e^{-R^2/4}$, and the Taylor sum contributes at most
\[
2e\Cder^m(k+m)^{\ksrc m}\sqrt{B+1}(8(R+m))^m e^{-R^2/4}.
\]
Since $\Cder^m(k+m)^{\ksrc m}\ge1$, the total is at most
\[
\Cder^m(k+m)^{\ksrc m}\sqrt{B+1}\cdot2(1+e)\bigl(8(R+m)\bigr)^m e^{-R^2/4}.
\]
For $R,m\ge2$, $8(R+m)\le(R+m+2)^2$ and $2(1+e)<8$, hence
\[
2(1+e)\bigl(8(R+m)\bigr)^m\le8(R+m+2)^{2m}\le(R+m+2)^{2m+2}\le(R+m+2)^{4m}.
\]
The combined prefactor has logarithm at most $4m\log(R+m+2)\le R^2/8$. The exterior is therefore bounded by $\Cder^m(k+m)^{\ksrc m}\sqrt{B+1}e^{-R^2/8}$.
\end{proof}

\subsection{The odd-order one-step bound}
\label{sub:one-step-odd}

For odd $m$, the $m$-th absolute moment is no longer supplied by moment matching. A single Cauchy--Schwarz step supplies it, and the Taylor denominator $m!$ prevents any larger overhead.

\begin{proposition}[Chi-square one-step replacement, odd order]
\label{prop:odd-order}
Let $m\ge3$ be odd and assume the remaining hypotheses of \Cref{lem:structured-replacement}. Then, on every $\mathcal F_i$-outcome,
\begin{align}
\label{eq:chisq-onestep-odd}
&\abs[\big]{\E_{\Acomp}[H_i\mid\mathcal F_i]-\E_{\G}[H_i\mid\mathcal F_i]}\nonumber\\
&\qquad\le\Cder^m(k+m)^{\ksrc m}\sqrt{B+1}\,d^{-(1/4-\rho/2)m}\nonumber\\
&\qquad\quad+\Cder^m(k+m)^{\ksrc m}\sqrt{B+1}\,e^{-R^2/8}.
\end{align}
\end{proposition}

\begin{proof}
Cancellation and the exterior estimate do not use parity. Only the interior absolute moment changes. Cauchy--Schwarz gives $\E_{\Acomp}[|\xi|^m]\le\sqrt{B+1}\sqrt{(2m-1)!!}$. For $m=3$, the exact Gaussian absolute moment $\E_{\G}[|\xi|^3]=2\sqrt{2/\pi}$ gives
\[
\frac{\sqrt{B+1}\sqrt{15}+2\sqrt{2/\pi}}6
\le\frac{\sqrt{15}+2\sqrt{2/\pi}}6\sqrt{B+1}
<\sqrt{B+1}.
\]
For odd $m\ge5$, bounding both absolute moments by $\sqrt{(2m-1)!!}$ yields coefficient at most $2\sqrt{B+1}\sqrt{(2m-1)!!}/m!\le\sqrt{B+1}$. At $m=5$ the ratio $2\sqrt{945}/120<1$, and increasing $m$ by two multiplies it by $\sqrt{(2m+1)(2m+3)}/((m+1)(m+2))<1$. Thus the interior acquires only $\sqrt{B+1}$.
\end{proof}

\subsection{The explicit dimension threshold}
\label{sub:explicit-threshold}

It remains to verify the radius condition used by these one-step bounds. The following elementary comparison makes the dimension threshold in \Cref{prop:chisq-route} non-asymptotic and controls the exterior sum.
\begin{lemma}[Log-power threshold]
\label{lem:log-power-threshold}
For every $\eta\in(0,1]$ and $M_{\log}\ge e/2$,
\begin{equation}
\label{eq:log-power}
d\ge(2M_{\log}/\eta)^{2/\eta}
\quad\Longrightarrow\quad M_{\log}\log d\le d^\eta.
\end{equation}
\end{lemma}

\begin{proof}
Set $x=2M_{\log}/\eta$ and $d_1=x^{2/\eta}$. Since $M_{\log}\ge e/2$ and $\eta\le1$, $x\ge e>\sqrt e$, so $d_1\ge e^{1/\eta}$. The function $f(d)=d^\eta/\log d$ is nondecreasing for $d\ge e^{1/\eta}$. At $d=d_1$, we have $M_{\log}\log d_1=(2M_{\log}/\eta)\log x=x\log x\le x^2=d_1^\eta$. Thus $f(d_1)\ge M_{\log}$, and monotonicity gives $f(d)\ge M_{\log}$ for every $d\ge d_1$.
\end{proof}

Since $\rho<1/4$ and $\alpha<\rho/8$, $\etr-\alpha>1/32$, so $\eta=2\etr-\alpha\in(3/32,1/2)$. \Cref{lem:log-power-threshold} with $M_{\log}=64$ gives $64d^\alpha\log d\le d^{2\etr}=R^2$. Moreover, $m\le d^\alpha<d^{\etr}=R$ and $d\ge16$ imply $R+m+2\le3d^{\etr}<d^2$, hence $\log(R+m+2)\le2\log d$ and therefore $R^2\ge32m\log(R+m+2)$. This is exactly the radius hypothesis of \Cref{lem:structured-replacement,prop:odd-order}.

With the radius condition verified, telescoping the two one-step bounds and the sandwich step complete the proof of \Cref{prop:chisq-route}; the exterior estimate and the odd-order case, where $\beta<1/2$ makes \eqref{eq:chisq-budget} hold automatically, are written out in \Cref{sub:proof-chisq-route}.

\section{Related work}
\label{sec:related-work}

\paragraph{The same NGCA model and test class.}
\citet{diakonikolas2025ptfngca} prove the arbitrary-component PTF lower bound at exponent $1/4-c$ and introduce the directional mollifier used here. Their Theorem~C.1 also gives a $\Theta(\log d)$-degree PTF using $\tilde\Theta(d^{m/4})$ samples against a worst-case moment-matching component, establishing worst-case tightness of $1/4$ in that regime. They ask whether structural assumptions on the scalar component permit a larger lower-bound exponent. \Cref{cor:conservative} has the form of their Theorem~1.6, with the constant $8$ in place of their unspecified $C^*$ and the same range $(0,1/4)$ of the slack. \Cref{prop:chisq-route} quantifies the effect of a chi-square promise inside this architecture: under the hypothesis of their low-degree and statistical-query theorems (their Theorems~D.1 and~D.3) it admits odd orders and removes the Markov penalty but leaves the exponent at $1/4$ (\Cref{rem:ldlr-comparison}); it does not resolve their open question.

\paragraph{Query-based and low-degree hardness.}
Moment-matching statistical-query bounds for robust Gaussian estimation originate with \citet{diakonikolas2017sqrobust}; \citet{diakonikolas2024sqngca} prove SQ lower bounds for NGCA under weaker component assumptions, and \citet{diakonikolas2024sosngca} prove sum-of-squares lower bounds. \citet{brennan2021sqlowdegree} establish the SQ/low-degree equivalence, surveyed in the broader context by \citet{wein2025lowdegree}. \citet{hsieh2026rigorous} turn a low-degree chi-squared bound into a theorem: after $\varepsilon$-Gaussian smoothing, no test of the permutation-invariant polynomials of degree at most $\varepsilon\log n/(C\log\log n)$ succeeds, where their $n$ is the ambient dimension (our $d$) (Theorem~1.2; the planted law need not be symmetric). This does not imply \Cref{thm:main}, whose tests are arbitrary PTFs of the unsmoothed samples.

\paragraph{Gaussian anti-concentration and pseudorandomness.}
The regular-direction derivation adapts the relative anti-concentration method of \citet{kane2014gotsman} to directional derivative tensors. Work on pseudorandom generators for Gaussian PTFs instead constructs low-seed distributions that fool every fixed test \citep{kane2011smallprg,odonnell2020fooling,kelley2022random,yao2025ptfprg}. The shared-direction NGCA mixture is not such a pseudorandom product distribution; its parameter of interest is the sample complexity.

\paragraph{Other testing models.}
Recent work applies related techniques to Gaussian mean estimation under realizable contamination \citep{diakonikolas2026realizable}, noisy random lifts of regular graphs \citep{yu2026ptfregular}, weak-to-strong testing in Gaussian models \citep{nagda2026weakstrong}, and planted-versus-planted testing \citep{skeja2026planted}. Concurrent work by \citet{diakonikolas2026ptfadditive} studies PTF lower bounds from low-degree testing lower bounds in additive noise models. No public technical manuscript was available, so we do not compare its noise model or sample exponent with \Cref{thm:main,prop:chisq-route}.

\section{Discussion and open problems}
\label{sec:discussion}

The constants are sufficient, not optimal, and the leading $1/4$ is a limitation of this mollifier, not a universal barrier. The finite-difference family has vanishing TV, the Gauss--Hermite family (\Cref{prop:constant-tv-component}) has TV at least $1/4$ but $\log(1+\chisq)=O(m)$ and meets the even-order budget only above a parameter-dependent threshold (\Cref{rem:constant-tv-budget}), and the Chebyshev-sign family has TV above $1/10$ and $\chisq<0.22$ at every order (\Cref{cor:every-parity}); none changes the exponent.

Two questions remain open. Can constant-TV structured components bypass the isotropic projection and admit PTF lower bounds above $1/4$? Can the branching $(k+q)^q$ be reduced, so that $\ksrc<2$? For the second question, the $4/3$ in $\ksrc=7/3$ is a choice rather than a barrier: $\exp(-x^{-\gamma})$ is Gevrey-$(1+1/\gamma)$ and would drive $\ksrc$ to $2+1/\gamma$ at an untracked constant (only $26$ for $\gamma=3$ is proved here), without changing the constant $8$ of the degree budget (\Cref{rem:cstar-eight}); $1$ is excluded because a compactly supported analytic function vanishes, and the remaining $2$ is that Gevrey-$1$ limit plus the branching $(k+q)^q$. The Chebyshev-sign family does have further structure ($0\le a_m^*/\varphi\le2$, perturbation supported in $[-2,2]$), which this mollifier does not use.
\label{mainbody:end}

\clearpage
\PaperHeaderSection{References}
\bibliographystyle{plainnat}
\bibliography{refs}
\clearpage
\appendix
\section{Tail estimates and the chi-square sample bound}
\label{app:replacement-proof}

\paragraph{Appendix dependency map.}
\Cref{sub:tail-bounds} proves the truncated moment bounds used in \Cref{lem:structured-replacement,prop:odd-order}. \Cref{sub:proof-chisq-route} applies the log-power threshold proved in \Cref{lem:log-power-threshold} and completes the non-asymptotic proof of \Cref{prop:chisq-route}. \Cref{app:source-contract-package} proves the mollifier bounds \Cref{prop:regular-direction,prop:source-pointwise-contract,prop:mollifier-branch-renormalization} used in \Cref{sec:problem}. \Cref{app:component-family} constructs the finite-difference family in \Cref{prop:finite-difference-component} and the Gauss--Hermite family in \Cref{prop:constant-tv-component}, and \Cref{rem:constant-tv-budget} checks that the latter meets the hypotheses of Part~1 of \Cref{prop:chisq-route}. \Cref{app:notation-ledger} collects the notation.

\subsection{Gaussian and chi-square tail moments}
\label{sub:tail-bounds}

\begin{proof}[Proof of \Cref{lem:gaussian-tail-moment}]
For $q=0$, Mills' ratio gives $\Prob_{\G}(|\xi|>R)\le\sqrt{2/\pi}\,R^{-1}e^{-R^2/2}\le e^{-R^2/2}$ when $R\ge2$. For $q\ge1$, the shift $z=R+u$ gives $z^2\ge R^2+u^2$ and $(R+u)^q\le2^q(R^q+u^q)$, hence
\[
\E_{\G}\bigl[|\xi|^q\1_{|\xi|>R}\bigr]
\le2^q e^{-R^2/2}\sqrt{\frac2\pi}\int_0^\infty(R^q+u^q)e^{-u^2/2}\,\dd u
=2^q e^{-R^2/2}\bigl(R^q+\E_{\G}[|\xi|^q]\bigr).
\]
Let $q'=2\lceil q/2\rceil\le q+1$. The even Gaussian moment identity gives $\E_{\G}[|\xi|^{q'}]=(q'-1)!!\le(q')^{q'/2}$, and Lyapunov's inequality gives $\E_{\G}[|\xi|^q]\le(\E_{\G}[|\xi|^{q'}])^{q/q'}\le(q')^{q/2}\le(q+1)^{q/2}\le(R+q)^q$, since $\sqrt{q+1}\le R+q$ for $R\ge2$. Since $2^{q+1}\le4^q$ for $q\ge1$, the Gaussian bound follows for $q\ge1$ as well, and with the $q=0$ case above it holds for all integers $q\ge0$.

For the chi-square claim, write $r=\dd\Acomp/\dd\G$. By \eqref{eq:chisq-def}, $\norm r_{L^2(\G)}^2\le B+1$. Cauchy--Schwarz and the Gaussian bound at order $2q$ give
\begin{align*}
\E_{\Acomp}\bigl[|\xi|^q\1_{|\xi|>R}\bigr]
&=\E_{\G}\bigl[r|\xi|^q\1_{|\xi|>R}\bigr]
\le\norm r_{L^2(\G)}\bigl(\E_{\G}[|\xi|^{2q}\1_{|\xi|>R}]\bigr)^{1/2}\\
&\le\sqrt{B+1}\,(4(R+2q))^q e^{-R^2/4}
\le\sqrt{B+1}\,(8(R+q))^q e^{-R^2/4},
\end{align*}
because $R+2q\le2(R+q)$.
\end{proof}

\subsection{Complete proof of the chi-square sample bound}
\label{sub:proof-chisq-route}

\begin{proof}[Proof of \Cref{prop:chisq-route}]
The zero polynomial is trivial. Assume $p\not\equiv0$. Since $\rho<1/4$ and $\alpha<\rho/8$,
\[
\etr-\alpha>\frac14-\frac{3\rho}4-\frac\rho8
=\frac14-\frac{7\rho}8>\frac1{32}>0.
\]
Thus $\eta\coloneqq2\etr-\alpha=\etr+(\etr-\alpha)\in(3/32,1/2)\subset(0,1]$. By \eqref{eq:d0-chi-statement}, $R=d^{\etr}\ge2$, $d\ge d_{\mathrm{loc}}(\rho/4)$, and the degree condition of \Cref{prop:degree-regime} holds.

Applying \Cref{lem:log-power-threshold} with $M_{\log}=64$ gives
\begin{equation}
\label{eq:chisq-radius-bound}
64d^\alpha\log d\le d^{2\etr}=R^2.
\end{equation}
Since $m\le d^\alpha<d^{\etr}=R$ and $R\ge2$, $R+m+2\le3d^{\etr}$. Also $d\ge16$ implies $3d^{\etr}<d^{1/2+1/4}<d^2$, so $\log(R+m+2)\le2\log d$. Therefore
\[
32m\log(R+m+2)\le64d^\alpha\log d\le R^2,
\]
as required by \Cref{lem:structured-replacement,prop:odd-order}. Moreover,
\begin{equation}
\label{eq:chisq-exp-margin}
d^{2\etr}\ge64d^\alpha\log d>64\log16>16\log40.
\end{equation}

For Part~1, let $m$ be even. For fixed $v$ and either sign $h$, telescoping with \Cref{lem:structured-replacement} gives
\[
\abs[\big]{\E_{\hidden^{\otimes n}}[h]-\E_{\Gd^{\otimes n}}[h]}
\le n(\Cder2^{\ksrc})^m d^{-E_\chi m}
+n(\Cder2^{\ksrc})^m d^{\ksrc\alpha m}\sqrt{B+1}\,e^{-d^{2\etr}/8}.
\]
For the interior sum, $n\le d^{(E_\chi-\varepsilon)m}$ gives at most $(\Cder2^{\ksrc}d^{-\varepsilon})^m$. The threshold makes the base at most $1/\sqrt{40}<1$, and $m\ge2$ gives at most $0.025$.

For the exterior sum, \eqref{eq:chisq-budget} gives $\sqrt{B+1}\le e^{d^{2\etr}/32}$. Since $n\le d^{(E_\chi-\varepsilon)m}$ and $E_\chi+\ksrc\alpha-\varepsilon=1/4-\rho/2-\varepsilon<1/4$,
\begin{align*}
n(\Cder2^{\ksrc})^m d^{\ksrc\alpha m}e^{-3d^{2\etr}/32}
&\le(\Cder2^{\ksrc})^m d^{(1/4-\rho/2-\varepsilon)m}e^{-3d^{2\etr}/32}\\
&\le(\Cder2^{\ksrc})^m d^{m/4}e^{-3d^{2\etr}/32}.
\end{align*}
Its logarithm is at most
\[
m\log(\Cder2^{\ksrc})+\frac14m\log d-\frac3{32}d^{2\etr}
\le\Bigl(\log(\Cder2^{\ksrc})+\frac14\Bigr)d^\alpha\log d-\frac3{32}d^{2\etr},
\]
where $m\le d^\alpha$ and $\log d\ge\log16>1$ justify the last inequality.
\Cref{lem:log-power-threshold} with $M_{\log}=32(\log(\Cder2^{\ksrc})+1/4)$ makes the first term at most $d^{2\etr}/32$. Hence, by \eqref{eq:chisq-exp-margin}, the logarithm is at most $-d^{2\etr}/16<-\log40=\log(0.025)$. The exterior sum is therefore at most $0.025$, and the total mollified error is at most $0.05$ for both signs. \Cref{prop:regular-direction,lem:renormalized-sandwich} then give $\Adv_{\Acomp,n}(p)\le0.99\cdot0.10+0.01=0.109<0.11$.

For odd $m\ge3$, $E_\chi-\beta/2>\varepsilon>0$ and $E_\chi<1/4$ imply $\beta<1/2$. Consequently,
\[
\log(1+B)\le\beta m\log d
<\frac12d^\alpha\log d
\le\frac1{128}d^{2\etr}<\frac1{16}d^{2\etr},
\]
so \eqref{eq:chisq-budget} holds automatically (the middle step is \eqref{eq:chisq-radius-bound} divided by $128$). For the odd-order interior term, write $L=\log(1+B)$. \Cref{prop:odd-order} and $n\le d^{(E_\chi-\beta/2-\varepsilon)m}$ give the bound
\[
n(\Cder2^{\ksrc})^m d^{-E_\chi m}e^{L/2}
\le(\Cder2^{\ksrc})^m d^{-(\beta/2+\varepsilon)m}e^{L/2}
\le(\Cder2^{\ksrc}d^{-\varepsilon})^m,
\]
because $L\le\beta m\log d$. The dimension threshold makes the final base at most $1/\sqrt{40}$, and $m\ge3$ gives at most $0.025$. Since $\beta>0$ gives $d^{(E_\chi-\beta/2-\varepsilon)m}\le d^{(E_\chi-\varepsilon)m}$, the exterior sum obeys the same bound as in Part~1. The sandwich step completes the proof.
\end{proof}

\section{Directional mollifier construction and derivative bounds}
\label{app:source-contract-package}

This appendix proves the regular-direction bound (\Cref{prop:regular-direction} with $\cdir=32$), the mollifier evaluation on the regular event (\Cref{prop:mollifier-branch-renormalization}), and the all-order pointwise derivative bound (\Cref{prop:source-pointwise-contract} with $\Cder=1072$ and $\ksrc=7/3$).  The arguments use the Gaussian relative anti-concentration method of \citet{kane2014gotsman} and the spherical tensor projection and directional mollifier structure of \citet{diakonikolas2025ptfngca}.

\subsection{Gaussian anti-concentration, spherical projection, and regular directions}
\label{sub:mollifier-regular-direction}

We begin with the one-dimensional relative anti-concentration estimate. Random rotations reduce its proof to root locations of a trigonometric polynomial.

\begin{lemma}[Scalar relative anti-concentration]
\label{lem:scalar-relative-anticoncentration}
Let $N,q\ge1$ be integers and let $r:\R^N\to\R$ be a nonzero polynomial of degree at most $q$.  For every $\eta>0$,
\[
 \Prob\bigl(|r(X)|\le \eta\,|D_Yr(X)|\bigr)
 \le 4q^2\eta,
\]
where $X,Y\sim\mathcal N(0,I_N)$ are independent and $D_Yr$ is the directional derivative in direction $Y$.
\end{lemma}

\begin{proof}
It is enough to consider $\eta\le(2q)^{-1}$, since otherwise the right-hand
side is at least $2q\ge1$.  For fixed $X,Y$, write
$z=e^{\mathrm i\theta}$ and
\[
 r(X_\theta)=z^{-q}Q(z),
 \qquad X_\theta=\cos\theta X+\sin\theta Y,
\]
where $Q$ has degree at most $2q$.  Outside the Gaussian-null set $\{X:r(X)=0\}$
we have $Q(1)=r(X)\neq0$, so $Q$ is not the zero polynomial.  Away from the
finite set on which $Q(z)=0$, which has Lebesgue measure zero in $\theta$,
\[
 \left|\frac{\partial_\theta r(X_\theta)}{r(X_\theta)}\right|
 \le q+\left|\frac{Q'(z)}{Q(z)}\right|.
\]
Factor $Q(z)=c\prod_{j=1}^{g}(z-r_j)$ with $c\neq0$ and $g\le2q$. If $g=0$, then $Q$ is constant and $Q'=0$. On the event $|r(X_\theta)|\le\eta|\partial_\theta r(X_\theta)|$ we would have $\eta^{-1}-q\le0$ because $Q'/Q=0$, whereas $\eta\le(2q)^{-1}$ gives $\eta^{-1}-q\ge q>0$; hence the event is empty. Now suppose $g\ge1$. If the event
$|r(X_\theta)|\le\eta|\partial_\theta r(X_\theta)|$ holds and
$\eta\le(2q)^{-1}$, then $|Q'(z)/Q(z)|\ge\eta^{-1}-q\ge(2\eta)^{-1}$, hence
$\min_j|z-r_j|\le2g\eta\le4q\eta$.  If $4q\eta\ge1$, then $4q^2\eta\ge q\ge1$ and the claim is trivial.  Now assume $4q\eta<1$, and set $a\coloneqq4q\eta\in(0,1)$.  For this $a$ and any $r_0\in\mathbb{C}$, the inequality $|e^{\mathrm{i}\theta}-r_0|\le a$ forces $\rho_0=|r_0|\ge1-a>0$ and, after rotating $\theta$,
\[
\cos\theta\ge\frac{1+\rho_0^2-a^2}{2\rho_0}
=\frac{1-a^2}{2\rho_0}+\frac{\rho_0}{2}
\ge\sqrt{1-a^2},
\]
by AM--GM.  Thus $|\theta|\le\arcsin(a)$, so the arc has angular width at most $2\arcsin(a)$.  The endpoints are a null set for Lebesgue measure on the circle.  Since $\arcsin(a)\le(\pi/2)a$, the normalized arc measure is at most $\frac{2\arcsin(a)}{2\pi}\le\frac{a}{2}$.  A union bound over the $g\le2q$ roots gives measure at most $2q\cdot(4q\eta/2)=4q^2\eta$.  Finally, averaging over the rotation preserves
the joint Gaussian law of $(X,Y)$, and the excluded set $\{r(X)=0\}$ is
Gaussian-null because $r$ is a nonzero polynomial, so it causes no extra case.
\end{proof}

A random output projection extends this scalar estimate to polynomial vector fields. Paley--Zygmund supplies a nondegenerate Jacobian on a fixed-probability event.

\begin{lemma}[Vector relative anti-concentration]
\label{lem:vector-relative-anticoncentration}
Let $N,M\ge1$ and $q\ge0$ be integers, and let $f=(f_1,\ldots,f_M):\R^N\to\R^M$ be a nonzero vector of polynomials each of degree at most $q$.  Let $M_X$ denote its Jacobian as a linear map from input directions to output coordinates.  Then, for every $\eta>0$,
\[
 \Prob\bigl(\norm{f(X)}_2\le\eta\fnorm{M_X}\bigr)
 \le 4096(q+1)^2\eta.
\]
\end{lemma}

\begin{proof}
If $q=0$, then $f$ is a nonzero constant and
$M_X=0$, so the displayed event is empty.  We may therefore assume $q\ge1$.
Otherwise let $Y$ be a standard Gaussian vector
in the output space and $W$ an independent standard Gaussian vector in the
input space.  For fixed $Y$, set $r_Y(x)=\langle Y,f(x)\rangle$.  Except for
a null set of $Y$, this is a nonzero polynomial, so the scalar lemma applies
in the input direction $W$ and
$D_Wr_Y(X)=\langle Y,M_XW\rangle$; this independence of $Y$ and $W$ is
important.

Since $f$ is a nonzero vector polynomial, $f(X)=0$ is a Gaussian-null event.
For $x$ outside this null set with $\norm{f(x)}_2\le\eta\fnorm{M_x}$, the inequalities $\norm{f(x)}_2>0$ and $\eta<\infty$ force $\fnorm{M_x}>0$.  Set
$Q=\norm{M_xW}_2^2$.  Then $\E Q=\fnorm{M_x}^2>0$ and, since $\operatorname{Var}(Q)=2\fnorm{M_x^\top M_x}^2\le2(\E Q)^2$, also
$\E Q^2\le3(\E Q)^2$.  Paley--Zygmund gives
$\Prob_W(Q\ge\fnorm{M_x}^2/2)\ge1/12$.  Condition on this event.  The two scalar
normal variables $\langle Y,f(x)\rangle/\norm{f(x)}_2$ and
$\langle Y,M_xW\rangle/\norm{M_xW}_2$ need not be independent, but a union bound is
sufficient: Gaussian tails give
$\Prob_Y(|\langle Y,f(x)\rangle|\le4\norm{f(x)}_2)\ge15/16$, while
$\Prob_Y(|\langle Y,M_xW\rangle|\ge\norm{M_xW}_2/4)\ge1/2$.
Thus their intersection has probability at least $7/16$.  On the intersection,
\[
 \frac{|r_Y(x)|}{|D_Wr_Y(x)|}
 \le 16\sqrt2\,\eta.
\]
Applying the scalar lemma to $r_Y$ (degree at most $q$) and averaging over
$(Y,W)$ yields
\[
 \frac{7}{192}\Prob_X(\norm{f(X)}_2\le\eta\fnorm{M_X})
 \le 4q^2(16\sqrt2\,\eta)\le 4(q+1)^2(16\sqrt2\,\eta),
\]
which is implied by the displayed $4096(q+1)^2\eta$ bound.
\end{proof}

Iterating the vector estimate over successive derivative orders gives simultaneous slow growth on one high-probability Gaussian event.

\begin{lemma}[Slow growth of the derivatives]
\label{lem:explicit-slow-growth}
Let $p$ be a polynomial of degree at most $k\ge1$, let $X\sim\mathcal N(0,I)$, and let $\delta\in(0,1)$.  With probability at least $1-\delta$,
\[
 \fnorm{\nabla^t p(X)}
 \le \left(4096\frac{(k+1)^3}{\delta}\right)^t |p(X)|
 \qquad (0\le t\le k).
\]
\end{lemma}

\begin{proof}
For each $0\le r<k$, if $\nabla^r p$ is identically zero or constant then
$\nabla^{r+1}p$ is identically zero and the corresponding comparison is
trivial.  Otherwise apply \cref{lem:vector-relative-anticoncentration}
to $f=\nabla^r p$.  Since the Jacobian of $f$ is a flattening of
$\nabla^{r+1}p$ and $(k-r+1)^2\le(k+1)^2$, choosing
$\eta=\delta/[4096k(k+1)^2]$ makes the failure probability at each order at
most $\delta/k$.  A union bound gives, simultaneously for all nontrivial
orders $r<k$,

\[
 \fnorm{\nabla^{r+1}p(X)}
 \le 4096\frac{k(k+1)^2}{\delta}\fnorm{\nabla^rp(X)}.
\]
Iterating and using $k(k+1)^2\le(k+1)^3$ proves the result.
\end{proof}

The Gaussian event is direction-independent. It remains to control the loss incurred when a full derivative tensor is projected onto one spherical direction.

\begin{lemma}[Spherical projection bound]
\label{lem:spherical-projection-interface}
For every fixed $X$ and every $1\le t\le k$, let $v$ be uniform on
$\sphere^{d-1}$.  Then
\[
 \E_v
 \frac{\fnorm{p^{[t],v}(X)}}{\fnorm{\nabla^t p(X)}}
 \leq
 (2t)^{t/2}d^{-t/4},
\]
where the ratio is defined to be zero when the denominator vanishes.
\end{lemma}

\begin{proof}
Let
\[
 W_t=\E_{v\sim\sphere^{d-1}}
       [v^{\otimes t}(v^{\otimes t})^\top].
\]
If $G=RU$ with $U$ uniform on the sphere and $R=\norm{G}_2$ for a standard
Gaussian vector $G\in\R^d$, then $R$ and $U$ are independent and
\[
 \E\bigl[G^{\otimes t}(G^{\otimes t})^\top\bigr]=\E[R^{2t}]W_t,
 \qquad \E[R^{2t}]\ge(\E R^2)^t=d^t.
\]
By Wick's formula,
$\E[G^{\otimes 2t}]=\sum_{\pi}T_\pi$ is a sum over the $(2t-1)!!$ pair
matchings.  Each matching tensor $T_\pi$ has entries in $\{0,1\}$ and exactly
$d^t$ ones, so $\fnorm{T_\pi}=d^{t/2}$.  Merging the first $t$ and the last $t$
indices of a $2t$-tensor into row and column indices preserves its Frobenius
norm and turns $\E[G^{\otimes 2t}]$ into $\E[G^{\otimes t}(G^{\otimes t})^\top]$.
The triangle inequality and $(2t-1)!!\le(2t)^t$ give
\[
 \fnorm{\E\bigl[G^{\otimes t}(G^{\otimes t})^\top\bigr]}
 =\fnorm{\E[G^{\otimes 2t}]}
 \le(2t-1)!!\,d^{t/2}
 \le(2t)^t d^{t/2},
\]
and therefore
\[
 \opnorm{W_t}
 \le\fnorm{W_t}
 =\frac{\fnorm{\E\bigl[G^{\otimes t}(G^{\otimes t})^\top\bigr]}}{\E[R^{2t}]}
 \le(2t)^t d^{-t/2}.
\]
By \cref{def:directional-tensor},
\[
 \fnorm{p^{[t],v}(X)}^2
 =\sum_{i_1,\ldots,i_t\in[n]}
  \inner[\big]{v^{\otimes t}}{M^{(i_1,\ldots,i_t)}(X)}^2,
\]
so
\[
 \E_v\fnorm{p^{[t],v}(X)}^2
 \le\opnorm{W_t}\fnorm{\nabla^t p(X)}^2
 \le(2t)^t d^{-t/2}\fnorm{\nabla^t p(X)}^2.
\]
Jensen's inequality for the square root gives the claim.
\end{proof}

\begin{proof}[Proof of \Cref{prop:regular-direction}]
Set
\[
 A_t=(2t)^{t/2}d^{-t/4},
 \qquad w_t=\frac{6}{\pi^2t^2},
\]
and define the nonnegative aggregate
\[
 S(v,X)=\sum_{t=1}^k w_t
 \frac{\fnorm{p^{[t],v}(X)}}{A_t\fnorm{\nabla^t p(X)}},
\]
with the convention $0/0=0$.  When $\fnorm{\nabla^t p(X)}=0$, every block of $\nabla^t p(X)$ vanishes and hence $\fnorm{p^{[t],v}(X)}=0$, so the convention is consistent.
By \cref{lem:spherical-projection-interface},
$\E_{v,X}S(v,X)\le1$.  Markov's inequality over $v$ gives a set of
directions of probability at least $0.99$ for which
$\E_XS(v,X)\le100$.  For each such direction, Markov over $X$ gives
$S(v,X)\le2500$ with probability at least $0.96$.  Hence, simultaneously for
all $t\le k$,
\[
 \frac{\fnorm{p^{[t],v}(X)}}{\fnorm{\nabla^t p(X)}}
 \le \frac{2500}{w_t}A_t
 \le C_{\mathrm{agg}}t^2A_t.
\]
Intersect this event with \cref{lem:explicit-slow-growth} at
$\delta=0.01$.  The resulting Gaussian event has probability at least
$0.95=1-\etadir$.

It remains to absorb the displayed factors.  At $\delta=0.01$, the slow-growth
lemma contributes at most
$409600(k+1)^3\le 3276800k^3$ per derivative step.  Also, for $1\le t\le k$, $t^2(2t)^{t/2}\le(2k)^t$, since $t^4\le2^tt^t$ for every $t\ge1$.  Since $C_{\mathrm{agg}}=2500\pi^2/6<4113$, the combined coefficient is at most
\[
 4113\,(6553600)^t k^{4t}.
\]
The numerical comparison $4113\cdot6553600<640^4$ upgrades this, for every
$t\ge1$, to $(640k)^{4t}=(\cdir k/\etadir)^{4t}$.
\end{proof}

The regular-direction event becomes useful for smoothing once the degree threshold places every cutoff argument on its unit plateau.

\begin{proposition}[Mollifier evaluation on the regular event]
\label{prop:mollifier-branch-renormalization}
Assume the regular-direction event of \cref{prop:regular-direction} and the degree condition of \Cref{prop:degree-regime}. Then $g_{p,v}(X)=g_{-p,v}(X)=1$ on the regular Gaussian event intersected with $\{p\neq0\}$. On $\{p=0\}$ the mollifier is $0$ by definition.
\end{proposition}

\begin{proof}
Restrict to the regular event intersected with $\{p\neq0\}$, so that every ratio below has a nonzero denominator.  For every $t\le k$, the regular-direction bound implies
\[
 d^{c_gt}\frac{\fnorm{p^{[t],v}(X)}^2}{p(X)^2}
 \le
 \left(\cdir k/\etadir\right)^{8t}
 d^{-(1/2-c_g)t}\le1.
\]
The cutoff therefore evaluates to one in every factor of the mollifier.

\end{proof}

For all-order replacement, this plateau argument must be supplemented by explicit derivative estimates for the cutoff itself.

\begin{lemma}[Explicit Gevrey-$4/3$ smooth cutoff]
\label{lem:explicit-smooth-cutoff}
There is a function $\cutoff:\R\to[0,1]$ such that
\[
 \cutoff(x)=1\quad(|x|\le1),\qquad
 \cutoff(x)=0\quad(|x|\ge3),
\]
and, for every integer $a\ge1$,
\[
 \|\cutoff^{(a)}\|_\infty
 \le26^a a^{4a/3}.
\]
\end{lemma}

\begin{proof}
Let $\psi(x)=0$ for $x\le0$ and $\psi(x)=e^{-x^{-3}}$ for $x>0$. Fix $x>0$ and let $z=u+\mathrm{i}v$ range over the disk $D(x,x/4)$. Then $u\ge3x/4$, $|v|\le x/4$, and $|z|\le5x/4$, so
\[
\Re(z^{-3})
=\frac{u(u^2-3v^2)}{|z|^6}
\ge\frac{(3x/4)((9/16-3/16)x^2)}{(5x/4)^6}
=\frac{1152}{15625}x^{-3}.
\]
Set $c=1152/15625$. Since $\psi$ is holomorphic on the right half-plane, Cauchy's estimate on this disk gives
\[
|\psi^{(a)}(x)|
\le 4^a a!x^{-a}e^{-cx^{-3}}.
\]
With $y=x^{-3}$, $y^{a/3}e^{-cy}\le(a/(3ce))^{a/3}$, and $a!\le a^a$, hence
\[
\|\psi^{(a)}\|_\infty
\le K^a a^{4a/3},
\qquad K\coloneqq\frac4{(3ce)^{1/3}}<4.740.
\]

Define $\psi_1(x)=\psi(1-x)\psi(1+x)$, $I_\psi=\int_{-1}^1\psi_1(u)\,\dd u$, and $\psi_2(x)=I_\psi^{-1}\int_{-\infty}^x\psi_1(u)\,\dd u$, with $\cutoff(x)=\psi_2(2+x)\psi_2(2-x)$. All one-sided derivatives of $\psi$ vanish at zero, so these functions are smooth. Since $\psi_2=0$ below $-1$ and $\psi_2=1$ above $1$, $\cutoff=1$ on $[-1,1]$ and $\cutoff=0$ outside $[-3,3]$. For $|u|<1$,
\[
-\log\psi_1(u)=(1-u)^{-3}+(1+u)^{-3}=\frac{2(1+3u^2)}{(1-u^2)^3}.
\]
On $|u|\le1/3$ we have $u^2\le1/9$, and $w\mapsto2(1+3w)/(1-w)^3$ is increasing on $[0,1)$ because its derivative is $12(1+w)/(1-w)^4>0$. Hence $\psi_1(u)\ge e^{-243/64}$, where $2(1+3/9)/(8/9)^3=243/64$. This interval has length $2/3$, hence $I_\psi\ge(2/3)e^{-243/64}$ and $I_\psi^{-1}\le(3/2)e^{243/64}<67$. The same monotonicity at $w=0$ gives $\psi_1(u)\le e^{-2}$ for $|u|<1$. For $a=1$, $\psi_2'=I_\psi^{-1}\psi_1$, so $\|\psi_2'\|_\infty\le67e^{-2}<26$. For $a\ge2$, Leibniz' rule and $\|\psi\|_\infty=1$ give $\|\psi_1^{(a-1)}\|_\infty\le(2K)^{a-1}(a-1)^{4(a-1)/3}$, and $(a-1)^{4(a-1)/3}\le a^{4a/3}$. Since $\psi_2^{(a)}=I_\psi^{-1}\psi_1^{(a-1)}$,
\[
\|\psi_2^{(a)}\|_\infty
\le I_\psi^{-1}\|\psi_1^{(a-1)}\|_\infty
\le67\,(2K)^{a-1}a^{4a/3}
\le26^a a^{4a/3},
\]
where the last step uses $2K<9.48<26$ and $67\cdot9.48<26^2$, so that $67(2K)^{a-1}\le67\cdot9.48\cdot26^{a-2}\le26^a$. The derivatives of $\psi_2(2+x)$ and $\psi_2(2-x)$ have disjoint supports $[-3,-1]$ and $[1,3]$, so at each point at most one factor is differentiated and $\|\cutoff^{(a)}\|_\infty\le\|\psi_2^{(a)}\|_\infty$.
\end{proof}

\subsection{Explicit Gevrey cutoff and all-order derivative bounds}
\label{sub:mollifier-all-order}

In this subsection, $p^{[r]}$ denotes the $r$-th directional derivative tensor $p^{[r],v}$ for the fixed replacement direction $v$.  The factor $p^{[r]}e_i^{\otimes r'}$ contracts the sample-coordinate indices selected by the replacement position $i$, and $\fnorm{p^{[r]}e_i^{\otimes r'}}\le\fnorm{p^{[r]}}$.  Thus the scalar line derivative of order $r$ is one coordinate of $p^{[r]}$.

Propagation from a reference point and all-order differentiation play separate roles.  The Taylor order $q$ below is not confused with the polynomial tensor order $r$.

\begin{lemma}[Nearby-point propagation]
\label{lem:appendix-nearby-point}
Let $I=[-d^{c_t},d^{c_t}]$, let $c_g/2-c_t=\Delta>0$, let $k\ge1$, and let $p$ be a polynomial of degree at most $k$.  Suppose that for
some reference point $\xi^*\in I$,
\[
 \fnorm{p^{[r]}(\xi^*)}^2
 \le 3d^{-c_gr}p(\xi^*)^2
 \qquad (0\le r\le k).
\]
Then, for all $d\ge d_{\mathrm{loc}}(\Delta)$ and all $\xi\in I$,
\[
 \fnorm{p^{[r]}(\xi)}^2
 \le \tfrac{61}{19}d^{-c_gr}p(\xi)^2
 \qquad (0\le r\le k),
\]
where $d_{\mathrm{loc}}(\Delta)$ is chosen so that $3(e^4-1)d_{\mathrm{loc}}(\Delta)^{-\Delta}\le1/20$.
Here the scalar line and all other coordinates are fixed, and the displayed
constant is conditional only on the reference-point inequality and the directional
Taylor identities.
\end{lemma}

\begin{proof}
Set $F_r(\xi)=\fnorm{p^{[r]}(\xi)}^2$.  For every integer $t\ge1$, Leibniz' rule gives
\[
 F_r^{(t)}(\xi^*)
 =\sum_{j=0}^{t}\binom{t}{j}
 \inner[\big]{D_{i,v}^{j}p^{[r]}(\xi^*)}{D_{i,v}^{t-j}p^{[r]}(\xi^*)}.
\]
Moreover, $D_{i,v}^{j}p^{[r]}=p^{[r+j]}e_i^{\otimes j}$ is an order-$r$ sub-tensor of $p^{[r+j]}$ and vanishes when $r+j>k$.  Cauchy--Schwarz and the reference-point inequality therefore give
\[
 |F_r^{(t)}(\xi^*)|
 \le\sum_{j=0}^{t}\binom{t}{j}
 \fnorm{p^{[r+j]}(\xi^*)}\fnorm{p^{[r+t-j]}(\xi^*)}
 \le 3\,2^t d^{-c_g(r+t/2)}p(\xi^*)^2.
\]
The same estimate with $r=0$ controls $F_0=p^2$.  Since
$|\xi-\xi^*|\le2d^{c_t}$, the exact Taylor expansion of the polynomial $F_r$ and
$\Delta=c_g/2-c_t$ give, for $d\ge1$,
\[
 |F_r(\xi)-F_r(\xi^*)|
 \le 3d^{-c_gr}p(\xi^*)^2
 \sum_{t\ge1}\frac{4^t}{t!}d^{-\Delta t}
 \le 3(e^4-1)d^{-\Delta}d^{-c_gr}p(\xi^*)^2.
\]
Choose $d_{\mathrm{loc}}(\Delta)$ so that $3(e^4-1)d_{\mathrm{loc}}(\Delta)^{-\Delta}\le1/20$.  If
$p(\xi^*)=0$, then $p^{[s]}(\xi^*)=0$ for $1\le s\le k$ by the reference-point inequalities and $p^{[s]}\equiv0$ for $s>k$ since $p$ has total degree at most $k$, so the display above gives $F_r^{(t)}(\xi^*)=0$ for every $t$ and the polynomial $F_r$ vanishes on $I$.  Otherwise
the case $r=0$ yields $p(\xi)^2\ge\tfrac{19}{20} p(\xi^*)^2$, that is
$p(\xi^*)^2\le\tfrac{20}{19}p(\xi)^2$.  For $1\le r\le k$,
\[
 F_r(\xi)
 \le\bigl(3+\tfrac1{20}\bigr)d^{-c_gr}p(\xi^*)^2
 \le\tfrac{61}{19}d^{-c_gr}p(\xi)^2.
\]
The case $r=0$ is immediate.
\end{proof}

These propagated bounds also rule out an isolated zero of the line polynomial unless it vanishes identically. This is exactly the alternative needed for smoothness of the sign-mollified test.

\begin{lemma}[Smoothness on the zero-free branch]
\label{lem:good-branch-smoothness}
Fix all coordinates except the replacement scalar, let $p$ be a polynomial of degree at most $k\ge1$, and write
\[
 P(\xi):=p(x^{(1)},\ldots,\bar y+\xi v,\ldots,y^{(n)}),
 \qquad \xi\in I.
\]
Assume the nearby-point conclusion of \cref{lem:appendix-nearby-point}
holds on $I$.  Then either $P$ is identically zero on $I$, in which case the
convention in \cref{def:directional-source-mollifier} gives
$h\equiv0$ on the line, or $P$ has no zero on $I$.  In the latter case
$\sgn(P)$ is constant on $I$, and the
mollifier $g$ and $h=\sgn(P)g$ are $C^\infty$ on $I$.
\end{lemma}

\begin{proof}
The line derivative $P^{(r)}(\xi)$ is one coordinate of the directional
derivative tensor $p^{[r],v}$, so the nearby-point conclusion implies
\[
 |P^{(r)}(\xi)|^2\le \tfrac{61}{19}d^{-c_gr}P(\xi)^2
 \qquad (1\le r\le k).
\]
If $P(\xi_0)=0$ at some point of $I$, this inequality forces
$P^{(r)}(\xi_0)=0$ for every $1\le r\le k$.  Since $P$ has degree at most
$k$, its Taylor expansion at $\xi_0$ is therefore identically zero.  Otherwise
$P$ has no zero on the connected interval $I$, so its sign is constant there;
the cutoff arguments are smooth because their denominator $P(\xi)^2$ never
vanishes.  The claim follows.
\end{proof}

On this zero-free branch, repeated product and quotient differentiation yields a uniform bound at every order, with the polynomial degree entering only through $k+q$.

\begin{lemma}[All-order derivative bound for the mollified test]
\label{lem:appendix-all-order}
Assume $k\ge1$, let $p$ have degree at most $k$, and assume the conclusion of \cref{lem:appendix-nearby-point} on $I$.
Let $\cutoff$ be the cutoff from \cref{lem:explicit-smooth-cutoff}.
If the scalar line vanishes identically then $h\equiv0$.  Otherwise $h$ is $C^\infty$ on $I$ and, for every integer $q\ge0$ and every $\xi\in I$,
\[
 |D_{i,v}^qh(\xi)|
 \le \Cder^q(k+q)^{(7/3)q}d^{-c_gq/2},
 \qquad \Cder=1072.
\]
The exponent $7/3$ is a sufficient bound for the explicit Gevrey-$4/3$ cutoff and
product/quotient-rule induction above; it does not require $q\le k$.
\end{lemma}

\begin{proof}
On the zero-free branch, define the admissible contraction ratios
\[
 R_{b,b';c,c'}\coloneqq
 \frac{\inner{p^{[b]}e_i^{\otimes b'}}{p^{[c]}e_i^{\otimes c'}}}{P^2},
 \qquad 0\le b'\le b,\quad0\le c'\le c,\quad b-b'=c-c'.
\]
Here $e_i$ is the $i$-th standard basis vector of $\R^n$ and $p^{[r]}e_i^{\otimes s}$ has rank $r-s$. Its components are $D_{j_{s+1},v}\cdots D_{j_r,v}D_{i,v}^s p$ evaluated on the line, which are well defined because $p^{[r]}$ is symmetric in its $r$ sample indices; its norm squared is $\sum_{j_{s+1},\ldots,j_r}(D_{j_{s+1},v}\cdots D_{j_r,v}D_{i,v}^sp)^2$. The inner product is over the remaining free sample indices. Thus the last condition is precisely the compatibility of ranks, not an invariant that is constant under differentiation. Also $D_{i,v}(p^{[r]}e_i^{\otimes s})=p^{[r+1]}e_i^{\otimes(s+1)}$, $\fnorm{p^{[r]}e_i^{\otimes s}}\le\fnorm{p^{[r]}}$, and the tensor vanishes when $r>k$.

Writing $P(\xi)$ for the line polynomial and $u_r=d^{c_gr}R_{r,0;r,0}$, every term in the expansion of $D_{i,v}^qg$ has the form
\[
 C\,d^{c_g\kappa/2}
 \prod_{(a,r)\in\mathcal A}\cutoff^{(a)}(u_r)
 \prod_{(b,b',c,c')\in\mathcal B}R_{b,b';c,c'},
\]
with an integer coefficient $C$ and invariants
\[
 |\mathcal A|=k,
 \qquad \sum_{(a,r)\in\mathcal A}a\le q,
 \qquad |\mathcal B|\le 2q,
 \qquad -\kappa+\sum_{\mathcal B}(b+c)=q.
\]
Every quadruple in $\mathcal B$ remains admissible. The index collection $\mathcal B$ is a multiset: distinct differentiations may produce the same contraction. The induction starts from $C=1$, $\kappa=0$, $\mathcal B=\emptyset$, and $a=0$ on all $k$ factors. Differentiating a cutoff factor $\cutoff^{(a_r)}(u_r)$ gives
\[
\cutoff^{(a_r+1)}(u_r)d^{c_gr}\bigl(2R_{r+1,1;r,0}-2R_{r,0;r,0}R_{1,1;0,0}\bigr).
\]
The first child adds one ratio factor and the second adds two; both add $2r$ to $\kappa$, raise $a_r$ by one, have absolute coefficients summing to $4$, and increase $-\kappa+\sum_{\mathcal B}(b+c)$ by one. Differentiating a general ratio gives
\[
D_{i,v}R_{b,b';c,c'}
=R_{b+1,b'+1;c,c'}+R_{b,b';c+1,c'+1}-2R_{b,b';c,c'}R_{1,1;0,0}.
\]
Here $R_{1,1;0,0}=\inner{D_{i,v}p}{p}/P^2$ on the line, so the last term is $D_{i,v}(P^{-2})=-2P^{-2}R_{1,1;0,0}$, which is why it appears in both rules.
Each child is admissible, increases $|\mathcal B|$ by at most one, has absolute coefficient weight at most $4$, and increases the same scalar invariant by one. At step $j<q$ one therefore has $|\mathcal B|\le2j<2q$, and the $\ell_1$ branching across the $k$ cutoff factors and the ratio factors is at most $4k+4|\mathcal B|\le4k+8j=4(k+2j)$. By AM--GM, the sum of absolute coefficients at order $q$ is at most $\prod_{j<q}4(k+2j)\le[4(k+q-1)]^q\le[4(k+q)]^q$. In particular $|\mathcal B|\le2q$ and $-\kappa+\sum_{\mathcal B}(b+c)=q$.

By the nearby-point lemma and Cauchy--Schwarz, each ratio factor is at most
$\tfrac{61}{19}d^{-c_g(b+c)/2}$ (and vanishes if its tensor order exceeds $k$).  The product
over $\mathcal B$ is therefore at most
$(\tfrac{61}{19})^{2q}d^{-c_g\sum_{\mathcal B}(b+c)/2}$.  Together with the prefactor
$d^{c_g\kappa/2}$ and the invariant $-\kappa+\sum(b+c)=q$, the net power of $d$
is $d^{-c_gq/2}$.  Cutoff factors of order $a=0$ contribute at most $1$.  The
positive-order factors satisfy $\sum_{a>0}a\le q$, and each order is at most $q$, so
\cref{lem:explicit-smooth-cutoff} gives
\[
 \prod_{a>0}\|\cutoff^{(a)}\|_\infty
 \le\prod_{a>0}(26a^{4/3})^a
 \le(26q^{4/3})^q.
\]
Here the bases $61/19$ and $26q^{4/3}$ exceed $1$ for $q\ge1$, so replacing
$|\mathcal B|\le2q$ and $\sum_{a>0}a\le q$ by their upper bounds only enlarges the product.
For $q\ge1$, using $q\le k+q$,
\begin{align*}
 |D_{i,v}^qg_{p,v}(\xi)|
 &\le\bigl[4(k+q)\bigr]^q(26q^{4/3})^q\bigl(\tfrac{61}{19}\bigr)^{2q}\,d^{-c_gq/2}\\
 &\le\bigl(4\cdot(61/19)^2\cdot26\bigr)^q(k+q)^q q^{4q/3}d^{-c_gq/2}\\
 &\le1072^q(k+q)^{7q/3}d^{-c_gq/2}.
\end{align*}
The numerical constant is kept as $\Cder^q$ rather than being absorbed into a larger power of $k+q$. It remains to pass from $g$ to $h$. Write $P$ for the line polynomial and $\sigma\coloneqq\sgn(P)$, which by \cref{lem:good-branch-smoothness} is a constant in $\{0,1\}$ on the connected zero-free interval $I$. Since $g_{p,v}=g_{-p,v}=g$ and $\sgn(-P)=1-\sigma$, we have $h_{p,v}=\sigma g$ and $h_{-p,v}=(1-\sigma)g$ on $I$. As $\sigma$ is constant, $D_{i,v}^qh_{p,v}=\sigma D_{i,v}^qg$ and $D_{i,v}^qh_{-p,v}=(1-\sigma)D_{i,v}^qg$, so $|D_{i,v}^qh_{\pm p,v}|\le|D_{i,v}^qg|$ for every $q\ge0$ and both signs; one of the two is $|D_{i,v}^qg|$ and the other vanishes. If the line polynomial vanishes identically, $h_{\pm p,v}\equiv0$ by definition. For $q=0$ the bound is simply $|h|\le1$, which agrees with $\Cder^0(k+0)^0=1$. This is the source of the exponent $\ksrc=7/3$ in the main theorem.
\end{proof}

\begin{proof}[Proof of \Cref{prop:source-pointwise-contract}]
On the well-behaved branch, first note that if $p(\xi^*)=0$, then the reference-point inequalities force $p^{[r],v}(\xi^*)=0$ for every $1\le r\le k$. The scalar line derivatives $P^{(r)}(\xi^*)$ are coordinates of these tensors, so the degree-$\le k$ polynomial $P$ vanishes identically, and the convention gives $h_{\pm p,v}\equiv0$ on $I$. Otherwise $p(\xi^*)\ne0$, and the hypothesis of \cref{lem:appendix-nearby-point} at $r=0$ reads $p(\xi^*)^2\le3p(\xi^*)^2$ and holds trivially, while for $1\le r\le k$ it is the reference-point inequality. Hence the lemma propagates the
reference-point inequalities to $I$, \cref{lem:good-branch-smoothness} supplies
smoothness, and \cref{lem:appendix-all-order} gives the derivative bound.
On the complementary branch, fix $\xi\in I$.  If $p(\xi)=0$, then
\cref{def:directional-source-mollifier} sets $h_{\pm p,v}(\xi)=0$.  Otherwise the
negation of the reference-point condition supplies some $r\in[k]$ with
\[
  \fnorm{p^{[r]}(\xi)}^2 > 3d^{-c_gr}p(\xi)^2.
\]
The corresponding cutoff factor vanishes because $\cutoff=0$ on $[3,\infty)$, so
$g_{p,v}(\xi)=g_{-p,v}(\xi)=0$ and hence $h_{\pm p,v}(\xi)=0$.
\end{proof}

\section{Moment-matching component families}
\label{app:component-family}

The following construction shows that the bounded-$\chisq$, $m$-moment-matching promise class in \Cref{prop:chisq-route} is nonempty for every integer $m\ge2$. Since $\chisq(a_m\|\varphi)=O(m^{-2})$, Cauchy--Schwarz gives $\TV(a_m,\varphi)=O(m^{-1})\to0$; the family is a non-vacuity witness, not a constant-total-variation hard instance.

\begin{proposition}[Finite-difference component]
\label{prop:finite-difference-component}
Let $\varphi$ denote the density of $\G$. For every integer $m\ge2$, there exists a non-Gaussian Lebesgue probability density $a_m$ on $\R$ such that:
\begin{enumerate}[label=\textup{(\roman*)}]
  \item $a_m$ matches the first $m$ moments of $\G$;
  \item $\chisq(a_m\|\varphi)=O(m^{-2})$;
  \item the $(m+1)$-st moment of $a_m$ differs from that of $\G$ by $\Theta\bigl(m^{-3/2}(2e)^{-m}\bigr)$.
\end{enumerate}
\end{proposition}

\begin{proof}
Let $K_r(u)\coloneqq(2r)^{-1}\1_{[-r,r]}(u)$, set $h\coloneqq(m+1)^{-1}$ and $r\coloneqq(10(m+1)^2)^{-1}$, and define
\[
s_m(x)\coloneqq\sum_{j=0}^{m+1}(-1)^j\binom{m+1}{j}K_r(x-jh).
\]
The separation $2r=1/(5(m+1)^2)<h$ makes the intervals $[jh-r,jh+r]$ pairwise disjoint and contained in $[-r,1+r]\subseteq[-0.1,1.1]$, on which $\varphi\ge\varphi(1.1)>0.21$. Set $\varepsilon_m\coloneqq c\,r\,2^{-(m+1)}$ with $c=0.1$, and define $a_m\coloneqq\varphi+\varepsilon_m s_m$.

The binomial theorem gives $\int s_m=0$, so $a_m$ integrates to one. For any polynomial $P$ of degree at most $m$, the map $j\mapsto\E[P(jh+U)]$ with $U\sim K_r$ is a polynomial in $j$ of degree at most $m$, so its $(m+1)$-st finite difference vanishes. Hence $\int P(x)s_m(x)\,\dd x=0$, proving (i).

Disjointness gives $\norm{s_m}_\infty\le2^{m+1}/(2r)$ and $\norm{s_m}_1=2^{m+1}$. Therefore $\varepsilon_m\norm{s_m}_\infty\le c/2=0.05<\varphi(1.1)$, so $a_m\ge0$ everywhere. Moreover,
\begin{align*}
\chisq(a_m\|\varphi)
&=\varepsilon_m^2\int_{-r}^{1+r}\frac{s_m(x)^2}{\varphi(x)}\,\dd x
\le\frac{\varepsilon_m^2}{\varphi(1.1)}\norm{s_m}_\infty\norm{s_m}_1\\
&\le\frac{c^2r}{2\varphi(1.1)}=O(r)=O(m^{-2}),
\end{align*}
which proves (ii).

Expanding $(jh+U)^{m+1}=(jh)^{m+1}+$ (terms of degree at most $m$ in $j$), every lower-degree term vanishes under the $(m+1)$-st finite difference, while
\[
\sum_{j=0}^{m+1}(-1)^j\binom{m+1}{j}j^{m+1}=(-1)^{m+1}(m+1)!.
\]
Thus the first unmatched moment has exact magnitude
\begin{align*}
\abs[\bigg]{\int_\R x^{m+1}\bigl(a_m(x)-\varphi(x)\bigr)\,\dd x}
&=\varepsilon_m\frac{(m+1)!}{(m+1)^{m+1}}\\
&=\frac{c}{10(m+1)^2}2^{-(m+1)}\frac{(m+1)!}{(m+1)^{m+1}}.
\end{align*}
Stirling's formula $(m+1)!=\sqrt{2\pi(m+1)}(m+1)^{m+1}e^{-(m+1)}(1+o(1))$ gives magnitude $\Theta(m^{-3/2}(2e)^{-m})$. In particular, $a_m$ is not Gaussian, proving (iii).
\end{proof}

The preceding family has vanishing TV. The following Gauss--Hermite construction, adapted from \citet{diakonikolas2017sqrobust}, instead has a uniform TV lower bound, at the cost of exponential-in-$m$ chi-square growth.

\begin{proposition}[Constant-TV Gauss--Hermite component]
\label{prop:constant-tv-component}
For every even integer $m\ge30$, there exists a positive continuous Lebesgue probability density $q_m$ on $\R$, with all moments finite, such that:
\begin{enumerate}[label=\textup{(\roman*)}]
  \item $q_m$ matches the first $m$ moments of $\G$;
  \item $\TV(q_m,\G)\ge1/4$;
  \item $\log(1+\chisq(q_m\|\G))\le2m$.
\end{enumerate}
\end{proposition}

\begin{proof}
Set $L=m/2+1\ge16$. Let $x_{L,1},\ldots,x_{L,L}$ be the zeros of the probabilists' Hermite polynomial $He_L$, and define
\[
w_{L,i}\coloneqq\frac{L!}{L^2He_{L-1}(x_{L,i})^2},
\qquad
\delta_L\coloneqq\frac1{L^2(\log L)^2},
\qquad
\mu_{L,i}\coloneqq\sqrt{1-\delta_L}\,x_{L,i}.
\]
Let $q_m$ be the law of $Q_L\coloneqq\sum_{i=1}^L w_{L,i}\mathcal{N}(\mu_{L,i},\delta_L)$. Gauss--Hermite quadrature gives positive weights summing to one and, after adding independent $\mathcal{N}(0,\delta_L)$ noise, exact Gaussian moments through $2L-1$; see \citet[Lemma 4.3 and Corollary 4.4]{diakonikolas2017sqrobust}. Thus $q_m$ is a positive continuous density matching the first $m$ moments.

For total variation, set $r_L\coloneqq\sqrt{\delta_L\log L}=1/(L\sqrt{\log L})$ and $E_L\coloneqq\bigcup_{i=1}^L[\mu_{L,i}-r_L,\mu_{L,i}+r_L]$. Since $\varphi\le1/\sqrt{2\pi}$,
\[
\G(E_L)\le\frac{2Lr_L}{\sqrt{2\pi}}
=\sqrt{\frac2\pi}(\log L)^{-1/2}.
\]
Each component has outside-interval probability at most $e^{-r_L^2/(2\delta_L)}=L^{-1/2}$: the Gaussian tail satisfies $\Prob(|G|>t)\le\sqrt{2/\pi}\,t^{-1}e^{-t^2/2}$, and $t=\sqrt{\log L}\ge\sqrt{\log16}>\sqrt{2/\pi}$ for $L\ge16$, so the prefactor is at most one. Hence $Q_L(E_L)\ge1-L^{-1/2}$. Therefore
\[
\TV(Q_L,\G)\ge Q_L(E_L)-\G(E_L)
\ge1-L^{-1/2}-\sqrt{\frac2\pi}(\log L)^{-1/2}\ge\frac14,
\]
where the last expression is increasing and exceeds $0.2708$ at $L=16$.

For the chi-square bound, let $f_{L,i}$ be the density of $\mathcal{N}(\mu_{L,i},\delta_L)$. Direct Gaussian integration gives
\[
\int_\R\frac{f_{L,i}f_{L,j}}{\varphi}\,\dd x
=\frac{\exp\!\left(\frac{\mu_{L,i}^2+\mu_{L,j}^2}{2(2-\delta_L)}-\frac{(\mu_{L,i}-\mu_{L,j})^2}{2\delta_L(2-\delta_L)}\right)}{\sqrt{\delta_L(2-\delta_L)}}.
\]
The Hermite zeros are eigenvalues of the symmetric Jacobi matrix with off-diagonal entries $\sqrt1,\ldots,\sqrt{L-1}$, whose row sums, by Gershgorin's circle theorem, give $|x_{L,i}|\le2\sqrt L$. Hence $\mu_{L,i}^2\le4(1-\delta_L)L$, so
\[
\frac{\mu_{L,i}^2+\mu_{L,j}^2}{2(2-\delta_L)}\le\frac{4(1-\delta_L)}{2-\delta_L}L<2L,
\]
and $\sqrt{\delta_L(2-\delta_L)}\ge\sqrt{\delta_L}$ because $\delta_L\le1/256$; dropping the negative quadratic term yields
\[
1+\chisq(Q_L\|\G)
=\sum_{i,j}w_{L,i}w_{L,j}\int_\R\frac{f_{L,i}f_{L,j}}{\varphi}\,\dd x
\le L(\log L)e^{2L}.
\]
Since $\log L+\log\log L\le L$ for $L\ge2$,
\[
\log(1+\chisq(Q_L\|\G))\le3L=\frac32m+3\le2m. \qedhere
\]
\end{proof}

The construction is compatible with the even-order budget once the dimension exceeds a threshold that depends on the parameters.

\begin{remark}[Compatibility with the even chi-square budget]
\label{rem:constant-tv-budget}
Fix $\rho\in(0,1/4)$, $\alpha\in(0,\rho/8)$, and $\varepsilon>0$ with $E_\chi(\rho,\alpha)>\varepsilon$, and let $d\ge D_\chi(\rho,\alpha,\varepsilon)$ satisfy $d^\alpha\ge30$. Then for every even integer $m$ with $30\le m\le d^\alpha$, the law $q_m$ meets every hypothesis of Part~1 of \Cref{prop:chisq-route}: it is absolutely continuous with finite Pearson divergence by \Cref{prop:constant-tv-component}, it matches the first $m$ moments, and it satisfies the budget \eqref{eq:chisq-budget}. For the last point, \Cref{prop:constant-tv-component} gives $\log(1+\chisq(q_m\|\G))\le2m\le2d^\alpha$, so it suffices to know $2d^\alpha\le d^{2\etr}/16$, which is equivalent to $32d^\alpha\le d^{2\etr}$ with $\etr=1/4-3\rho/4$. Since $\alpha<\rho/8\le1/8-3\rho/8$, we have $2\etr-\alpha>3\alpha$, hence $d^{2\etr-\alpha}>(d^\alpha)^3\ge30^3>32$. Part~1 therefore applies to $q_m$ with the same sample-size exponent $E_\chi-\varepsilon$.\end{remark}

The Gauss--Hermite family needs an even order and a divergence growing with $m$. The Chebyshev-sign family of \Cref{prop:chebyshev-sign-component}, stated in \Cref{sub:witness-families}, works at every order and has bounded divergence; its perturbation is the sign of a Chebyshev polynomial, which is orthogonal to all polynomials of lower degree on $[-2,2]$.

\begin{proof}[Proof of \Cref{prop:chebyshev-sign-component}]
Since $\varphi(x)\ge\varphi(2)$ on $[-2,2]$ and the perturbation $\varphi(2)s_m$ has absolute value $\varphi(2)$ there, $a_m^*\ge\varphi-\varphi(2)\1_{[-2,2]}\ge0$ on $\R$; and $0\le a_m^*\le\varphi+\varphi(2)\1_{[-2,2]}$, so all moments are finite. Write $s_m(x)\coloneqq\Sign(U_{m+1}(x/2))\1_{[-2,2]}(x)$. For $0\le t\le m$, the substitution $x=2\cos\theta$ gives
\[
\int_\R x^t s_m(x)\,\dd x
=2^{t+1}\int_0^\pi \cos^t\theta\,\sin\theta\,\Sign\!\bigl(\sin((m+2)\theta)\bigr)\,\dd\theta.
\]
The function $\theta\mapsto\cos^t\theta\sin\theta$ is an odd trigonometric polynomial of degree $t+1$, that is, a linear combination of $\sin\theta,\ldots,\sin((t+1)\theta)$. The square wave $\Sign(\sin(N\theta))$ with $N\coloneqq m+2$ has the $L^2(0,\pi)$ Fourier sine series $\frac4\pi\sum_{r\ge0}\sin((2r+1)N\theta)/(2r+1)$, whose frequencies all satisfy $(2r+1)N\ge N=m+2>t+1$. By orthogonality of the sine functions on $(0,\pi)$ and Parseval's identity, the integral vanishes. This proves the moment matching, since $\int_\R x^t\varphi\,\dd x$ is the $t$-th Gaussian moment; the case $t=0$ gives $\int_\R s_m\,\dd x=0$, so $a_m^*$ integrates to one.

For the total-variation distance, the perturbation $\varphi(2)s_m$ has constant absolute value $\varphi(2)$ on $[-2,2]$, so
\[
\TV(a_m^*,\G)=\frac12\int_\R|a_m^*-\varphi|\,\dd x=\frac12\,\varphi(2)\cdot4=2\varphi(2).
\]
For the divergence, the perturbation vanishes off $[-2,2]$ and $1/\varphi(x)=\sqrt{2\pi}\,e^{x^2/2}\le\sqrt{2\pi}\,e^2$ on $[-2,2]$, so
\[
\chisq(a_m^*\|\G)=\int_\R\frac{(a_m^*-\varphi)^2}{\varphi}\,\dd x
=\varphi(2)^2\int_{-2}^2\frac{\dd x}{\varphi(x)}
\le4\varphi(2)^2\sqrt{2\pi}\,e^2=4\varphi(2).
\]
Numerically $2\varphi(2)\approx0.1080>1/10$ and $4\varphi(2)\approx0.2160<0.22$.
\end{proof}

\begin{remark}[The odd-order bound at every odd order]
\label{rem:chebyshev-odd-order}
Fix $\rho\in(0,1/4)$, $\alpha\in(0,\rho/8)$, $\varepsilon>0$, and an odd $m\ge3$. The law $a_m^*$ matches the first $m$ moments of $\G$ and has $B\coloneqq\chisq(a_m^*\|\G)<0.22$ by \Cref{prop:chebyshev-sign-component}, so $\log(1+B)<\log1.22<0.2$. Hence for every $\beta>0$ with $E_\chi(\rho,\alpha)-\beta/2>\varepsilon$, Part~2 of \Cref{prop:chisq-route} applies to $a_m^*$ as soon as $d\ge D_\chi(\rho,\alpha,\varepsilon)$, $m\le d^\alpha$, and $\beta m\log d\ge\log(1+B)$, that is, $d\ge(1.22)^{1/(\beta m)}$; and Part~1 applies to $a_m^*$ at the even order $m-1$ as soon as $d\ge D_\chi(\rho,\alpha,\varepsilon)$ and $m-1\le d^\alpha$, since $\log(1+B)<0.2$ while $d\ge D_\chi\ge2^{1/\etr}$ gives $d^{2\etr}/16\ge1/4$. The budget parameter $\beta$ is therefore not tied to the component: it can be taken arbitrarily small, at the price of the dimension threshold $(1.22)^{1/(\beta m)}$. By \Cref{rem:no-gain}, Part~2 at order $m$ gives a larger bound than Part~1 at order $m-1$ exactly when $\beta/2<(E_\chi-\varepsilon)/m$, and $\beta$ may be chosen in that range, so the odd-order bound is a strict gain over discarding the $m$-th moment for this family. \Cref{cor:every-parity} gives the single-slack form at the allocation \eqref{eq:cor-allocation}.
\end{remark}

\section{Summary of notation}
\label{app:notation-ledger}

\begin{table}[ht]
  \centering
  \caption{Symbols used in the Moment--Markov and chi-square bounds.}
  \label{tab:parameter-ledger}
  \small
  \begin{tabular}{@{}>{\raggedright\arraybackslash}p{0.23\linewidth}>{\raggedright\arraybackslash}p{0.71\linewidth}@{}}
    \toprule
    Symbol & Meaning \\
    \midrule
    $d,n$ & Ambient dimension and sample count; $v\in\sphere^{d-1}$ is shared by all samples. \\
    $d_{\mathrm{loc}}(\Delta)$ & Line threshold $(60(e^4-1))^{1/\Delta}$ in \Cref{prop:source-pointwise-contract}; not the $d_0$ of \Cref{thm:main}. \\
    $d_0(\rho,\alpha,\varepsilon)$ & Main dimension threshold \eqref{eq:d0-main}. \\
    $k$ & Total degree bound for $p:(\R^d)^n\to\R$; $1\le k\le d^\alpha$. \\
    $m$ & Moment-matching order; $m\le d^\alpha$, even in \Cref{thm:main} and Part~1 of \Cref{prop:chisq-route}, odd $m\ge3$ in Part~2. \\
    $p^{[t],v}(X)$ & Order-$t$ directional derivative tensor (\Cref{def:directional-tensor}). \\
    $\rho$ & Mollifier slack in $(0,1/4)$; $c_g=1/2-\rho$. \\
    $\alpha$ & Degree and moment budget exponent, $\alpha\in(0,\rho/8)$. \\
    $\varepsilon$ & Positive sample-exponent margin. \\
    $\etadir$ & Gaussian failure tolerance along a regular direction and in the sandwich, fixed at $0.05$. \\
    $c_t$ & Moment--Markov radius exponent, $c_t=1/4-\rho/2-\varepsilon/2$. \\
    $\etr$ & Chi-square radius exponent, $\etr=1/4-3\rho/4$. \\
    $R$ & Scalar replacement radius, $d^{c_t}$ or $d^{\etr}$ according to the route. \\
    $\cdir$ & Regular-direction constant, $\cdir=32$. \\
    $\Cder$ & All-order derivative prefactor, $\Cder=1072$. \\
    $\ksrc$ & Derivative order exponent, $\ksrc=7/3$. \\
    $c$ & Slack in \Cref{cor:conservative}, $c\in(0,1/4)$: exponent $1/4-c$, degree budget $d^{c/8}$. \\
    $E_0,E_\chi$ & Base exponents $1/4-\rho/2-(\ksrc+1/2)\alpha$ and $1/4-\rho/2-\ksrc\alpha$. \\
    $B,\beta$ & Chi-square budget $\chisq(\Acomp\|\G)\le B$; $\beta$ enters only Part~2 via $\log(1+B)\le\beta m\log d$. \\
    \bottomrule
  \end{tabular}
\end{table}

The Moment--Markov bound uses neither $B$, $\beta$, nor $\etr$. Part~1 of \Cref{prop:chisq-route} uses $B$ and $\etr$; its even-order exponent is independent of $\beta$.

\end{document}